\documentclass[a4paper,11pt]{article}

\usepackage[utf8]{inputenc}
\usepackage[american]{babel}
\usepackage[margin=2cm]{geometry}
\usepackage{tikz}
\usepackage{abraces}
\usepackage{amsmath}
\usepackage{amsthm}
\usepackage{doi}
\usepackage[noabbrev,capitalise]{cleveref}

\newtheorem{theorem}{Theorem}
\newtheorem{lemma}{Lemma}
\newtheorem{corollary}{Corollary}
\newtheorem{requirement}{Requirement}
\newtheorem{definition}{Definition}

\newcommand{\RMQ}{\mathrm{RMQ}}
\newcommand{\Rect}[1]{\mathrm{Rect}[#1]}
\newcommand{\RectOpen}[1]{\mathrm{Rect}(#1)}
\newcommand{\ceil}[1]{\left\lceil #1\right\rceil}
\newcommand{\floor}[1]{\left\lfloor #1\right\rfloor}
\newcommand{\Cup}{\mathbin{\mathaccent\cdot\cup}}  % Disjoint set union symbol
\newcommand{\Cups}{\Cup\cdots\Cup}
\newcommand{\G}[2]{G_{#1}^{(#2)}}

\begin{document}
% --------------------------------------------------------------------

\title{The Encoding Complexity of Two Dimensional \\ Range Minimum Data Structures%
  \thanks{A preliminary version of this paper appeared in the proceedings of the 21st European Symposium on Algorithms, 2013~\cite{BrodalBrodnikDavoodi13}.}}

\author{
  Gerth Stølting Brodal \\
  MADALGO\thanks{Center for Massive Data Algorithmics,
    a Center of the Danish National Research Foundation.},
  Department of Computer Science, Aarhus University, Denmark \\
  \texttt{gerth@cs.au.dk}
  \and
  Andrej Brodnik\thanks{Research supported by grant
    BI-DK/11-12-011: Algorithms on Massive Geographical LiDAR Data-sets - AMAGELDA.} \\
  University of Primorska, Department of Information Science and Technology, Slovenia \\
  University of Ljubljana, Faculty of Computer and Information Science, Slovenia \\
  \texttt{andrej.brodnik@upr.si}
  \and
  Pooya Davoodi\thanks{Research supported by NSF grant CCF-1018370 and BSF grant 2010437.} \\
  Polytechnic Institute of New York University, USA \\
  \texttt{pooyadavoodi@gmail.com}
}

\maketitle

\begin{abstract}
  In the two-dimensional range minimum query problem an input matrix $M$
  of dimension $m \times n$, $m\leq n$, has to be preprocessed into a
  data structure such that given a query rectangle within the matrix,
  the index of a minimum value within the query range can be reported. 
  We consider the space complexity of the encoding variant of
  the problem, where queries have access to the constructed data
  structure but cannot access the input matrix $M$, i.e., 
  all information must be encoded in the data structure. 
  Previously it was known how to solve the problem with space 
  $O(mn\cdot\min\{m,\lg n\})$ bits (and with constant query time), but the best
  lower bound was $\Omega(mn\lg m)$ bits, i.e., leaving a gap between the upper and
  lower bounds for non-quadratic matrices. 
  We show that this space lower bound is optimal for all values of $m$ and $n$, 
  $m\leq n$, by presenting an encoding data structure using $O(mn\lg m)$ bits. 
  Queries in the worst-case have to read the whole encoding to determine 
  the answer to a query.
\end{abstract}

% --------------------------------------------------------------------
\section{Introduction}
\label{sec:intro}
% --------------------------------------------------------------------

We study the problem of preprocessing a two dimensional array (matrix)
of values from a totally ordered universe into a data structure that
supports range minimum queries (RMQs) which return the \emph{index} $(i, j)$
of a cell containing the minimum value within a rectangular query range in the array. 
More formally, we design a data structure for an $m \times n$ matrix $M$ storing
$N=mn$ values, $m\leq n$, and each RMQ asks for the index $(i, j)$ of a minimum
value within a query range $[i_1..i_2]\times[j_1..j_2]$,
where $1\leq i_1\leq i\leq i_2\leq m$ and $1\leq j_1\leq j \leq j_2\leq n$. We refer to
this problem as the 2D-RMQ problem, in contrast with the 1D-RMQ
problem, where the input array is a one-dimensional array of size~$n$.

The range minimum data structure problem can be studied in two different models.
In the \emph{indexing} model, query algorithms can access the input matrix and
an additional indexing data structure, allowing for a trade-off 
between the query time and the size of the indexing data structure. 
In the \emph{encoding} model, queries can only access an encoding data structure, 
that must store all information relevant to answer queries, i.e., 
an information theoretic lower bound applies to the size of an encoding data structure.

The study of the 1D-RMQ and 2D-RMQ problems dates back to the 1980s, 
where data structures of linear number of words were proposed for both of the
problems \cite{GabowBentleyTarjan84,ChazelleRosenberg89}. 
Both problems have known applications including in information retrieval, 
computational biology, and databases \cite{Davoodi11}. 
In this paper, we study the space complexity of 2D-RMQ encoding data structures.

\subsection{Previous work}

\begin{table}
	 \caption{Previous and new results for 1D-RMQ ($m=1$) and 2D-RMQ problems, where $c\geq 1$ is an arbitrary constant.}
  \label{tab:previous-work}
  \centering
  \begin{tabular}{ccccccc}
    \multicolumn{1}{c}{} & \multicolumn{3}{c}{Indexing model}
    & \multicolumn{3}{c}{Encoding model} \\
    \multicolumn{1}{c}{} & Space (bits) & Query time & & Space (bits) & Query time & \\
    \hline
    \raisebox{-1,5ex}[0ex][0ex]{$m=1$}
    % indexing
    & $2n+o(n)$ & $O(1)$ & \cite{FischerHeun07}
    % encoding
    & $\geq 2n-O(\lg n)$ & & \cite{Fischer10} \\
    & $n/c$ & $\Theta(c)$ & \cite{BrodalDavoodiRao12}
    & $2n+o(n)$ & $O(1)$ & \cite{Fischer10}\\
    \hline
    % indexing
    & $O(mn\lg n)$ & $O(1)$ & \cite{YuanAtallah10}
    % encoding
    & $\Omega(mn\lg m)$ & & \cite{BrodalDavoodiRao12} \\
    % indexing
    $1<m<n$ 
    & $O(mn)$ & $O(1)$ & \cite{BrodalDavoodiRao12}
    % encoding
    & $O(mn\lg n)$ & $O(1)$ & \cite{BrodalDavoodiRao12} \\
    % indexing
    & $mn/c$ & $\Omega(c)$ & \cite{BrodalDavoodiRao12}
    % encoding
    & $O(mn\lg m)$ & $O(mn)$ & \textit{This paper} \\
    \hline
    \raisebox{-1,5ex}[0ex][0ex]{$m=n$}
    % indexing
    & \raisebox{-1,5ex}[0ex][0ex]{$mn/c$}
    & $O(c\lg^2 c)$ & \cite{BrodalDavoodiRao12}
    % encoding
    & $\Omega(m^2\lg m)$ & & \cite{DemaineLandauWeimann14} \\
    % indexing
    & & $O(c\lg c(\lg\lg c)^2)$ & \cite{BrodalDLRS16}
    % encoding
    & $O(m^2\lg m)$ & $O(1)$ & \cite{YuanAtallah10}  \\
    \hline
  \end{tabular}
\end{table}

There exists a long list of publications on the 1D-RMQ problem which
resolve various aspects of the problem including the space-efficiency
of the data structures. 
However, the literature on the 2D-RMQ problem is not so rich for
space-efficient data structures. 
In the following, we review previous results for
space-efficient encoding data structures
for both the 1D-RMQ and 2D-RMQ problems.

\paragraph{1D-RMQs.}

Let $A$ be an input array with $n$ totally ordered values which should be preprocessed into an
encoding data structure supporting 1D-RMQs on $A$. A standard approach to
solve this problem is to create the \emph{Cartesian tree}~\cite{Vuillemin80} of $A$, which
is a binary tree with $n$ nodes defined as follows: the root of the
Cartesian tree is labeled by $i$, where $A[i]$ is the minimum value
in $A$; the left and right subtrees of the root are recursively the
Cartesian trees of $A[1..i-1]$ and $A[i+1..n]$, respectively.

The property of the Cartesian tree is that the answer to a query with
range~$[i..j]$ is the label of the lowest common ancestor (LCA) of the
nodes with labels~$i$ and $j$. Indeed, the Cartesian tree stores a
partial ordering between the values that is sufficient to answer
1D-RMQs. This property has been utilized to design data structures
supporting 1D-RMQs in constant time \cite{GabowBentleyTarjan84,HarelTarjan84}.

The space usage of the 1D-RMQ data structures that rely on Cartesian
trees is the amount of space required to represent a Cartesian tree
plus the size of an LCA data structure. There exists a one-to-one
correspondence between the set of Cartesian trees and the set of
\emph{RMQ-distinct} arrays, 
where two arrays are considered to be RMQ-distinct if and only if there
exists a 1D-RMQ with different answers on these two arrays. 
The total number of binary trees with $n$ nodes is 
the Catalan number~$\binom{2n}{n}/(n+1)$ (see, e.g., \cite[page 67]{FlajoletSedgewick09}), and
thus the logarithm of this number yields an information-theoretic
lower bound on the number of bits required to store a 1D-RMQ 
encoding data structure, which is $2n-\Theta(\lg n)$ bits~\cite{Fischer10}.%
\footnote{$\lg n$ denotes the binary logarithm of $n$.}

Storing the Cartesian tree using a standard pointer-based representation 
and a linear-space LCA data structure takes $O(n\lg n)$ bits. 
There have been a number of attempts to design 1D-RMQ data
structures of size close to the lower bound. 
Sadakane~\cite{Sadakane07} and subsequently Fischer and Heun~\cite{FischerHeun11}
improved the space to $4n+o(n)$ and $2n+o(n)$ bits, respectively, 
by representing the Cartesian tree using succinct encoding of the
topology of the tree and utilizing the encoding to support LCA queries
(in fact, Fischer and Heun~\cite{FischerHeun11} proposed a representation of 
another tree which is a transformed Cartesian tree~\cite{DavoodiRamanSatti17}). 
Both of these data structures support 1D-RMQs in $O(1)$ time.

\paragraph{2D-RMQs.}

A standard range tree~\cite{Bentley79} over the rows of a matrix
with 1D-RMQ data structures as secondary structures at the nodes of the range tree can
be used to design a 2D-RMQ indexing data structure. This method was used to
give an indexing data structure of size $O(N\lg^2 N)$ bits that supports 2D-RMQs in
$O(\lg N)$ time \cite{GabowBentleyTarjan84}. Using a state of the art 1D-RMQ data
structures can improve the space to $O(N\lg N)$ bits.

The literature contains a number of results that have advanced the
performance of 2D-RMQ data structures in terms of preprocessing and
query times \cite{ChazelleRosenberg89,AmirFischerLewenstein07}, which ended in a brilliant
2D-RMQ indexing data structure of size $O(N)$ words (that is, $O(N\lg N)$ bits)
which can be constructed in $O(N)$ time and supports queries in $O(1)$
time \cite{YuanAtallah10}.

Although the complexity of the preprocessing and query times of 2D-RMQ
data structures have been settled, the space complexity of 2D-RMQ data
structures has been elusive.

In contrast with 1D-RMQs where the partial ordering of values can be
encoded in a linear number of bits using Cartesian trees, it has been
shown that encoding partial ordering of values for 2D-RMQs would
require super-linear number of bits (there is no ``Cartesian
tree-like'' data structure for 2D-RMQs) \cite{DemaineLandauWeimann14}. The number
of RMQ-distinct $n\times n$ matrices is $\Omega((\frac{n}{4}!)^n/4)$,
where two matrices are RMQ-distinct if there exists a 2D-RMQ with
different answers on the two matrices \cite{DemaineLandauWeimann14}. This
counting argument implies the information theoretic lower bound of $\Omega(N\lg N)$ bits for a 2D-RMQ encoding data structure for an
$n\times n$ matrix with $N=n^2$ values.

The above counting argument was later extended to rectangular $m\times
n$ matrices $M$, where $m\le n$, yielding the information-theoretic lower
bound $\Omega(N\lg m)$ bits on the space of 2D-RMQ data structures~\cite{BrodalDavoodiRao12}. 
This lower bound raised the question of
encoding the partial ordering of values for 2D-RMQs using space close to
the information theoretic lower bound. In other words, the new question shifted the focus
from designing 2D-RMQ data structures with efficient queries to
designing encoding data structures, which we simply call encodings,
that support 2D-RMQs disregarding the efficiency of queries. In fact,
the fundamental problem here is to discover whether the partial
ordering of values for 2D-RMQs can be encoded in $O(N\lg m)$ bits.

There exist simple answers to the above question which do not really
satisfy an enthusiastic mind. On the one hand, we can ensure that each
value in $M$ takes $O(\lg N)$ bits in the encoding data structure
by sorting the values and replacing each value 
with its rank, an integer in the range $0,\ldots,N-1$ using $\ceil{\lg(N-1)}$ bits
(recall that a query should report the index into the matrix containing a minimum value).
This provides a simple encoding of size $O(N\lg N)$ bits,
while this upper bound was already achieved by all the linear space
2D-RMQ data structures \cite{AmirFischerLewenstein07,ChazelleRosenberg89,YuanAtallah10}. On the
other hand, we can make a data structure of size $O(Nm)$ bits which
improves the size of the first encoding for $m=o(\lg n)$. This latter
encoding is achieved by taking the multi-row between every pair of rows
$i_1$ and $i_2$; making a one-dimensional array $R_{i_1 i_2}[1..n]$ for each multi-row by
assigning the minimum of the $k$-th column of the multi-row to $R_{i_1 i_2}[k]$;
encoding each array $R_{i_1 i_2}$ using a 1D-RMQ data structure of size $O(n)$ bits; and
making a 1D-RMQ data structure of size $O(m)$ bits for each column of
$M$. A 2D-RMQ $[i_1..i_2]\times[j_1..j_2]$ can be answered in constant time by querying the 
1D-RMQ data structure for $R_{i_1 i_2}$
to locate the column~$j$ containing the minimum value within the query range, 
followed by querying the 1D-RMQ data structure for column~$j$ with the query range $[j_1..j_2]$ to compute the row~$i$ containing the minimum~\cite{BrodalDavoodiRao12}.
Gawrychowski \textit{et al.}~\cite{GawrychowskiGorkiewiczSatti26}
showed that for every parameter $\kappa \in [1, \lg\lg n]$, 
there exists an encoding using $O(\kappa mn(\lg m + \lg\lg n))$ bits 
and supports 2D-RMQ queries in $O(\lg^{1/\kappa} n)$ time.

That the lower bound on the space complexity of 2D-RMQ encodings~\cite{BrodalDavoodiRao12} does not apply to the average case was shown by Golin \textit{et al.}~\cite{GolinIKRSS16},
who considered the case when $M$ contains independent identically-distributed random values.
Jo and Satti~\cite{JoSatti25} proved tight bounds on the space complexity of 2D-RMQ encodings for the case of bounded alphabets.
Davoodi \textit{et al.}~\cite{DavoodiILL15} considered indexing structures for higher dimensions, and
Jo \textit{et al.}~\cite{JoLingalaSatti21} considered encodings for
the generalization to 2D top-$k$ range reporting queries, 
where queries should return the $k$ smallest values in a query range in either sorted or unsorted order.
Jayapaul {et al.}~\cite{JayapaulJRRS16}
considered the nearest larger neighbor problem, where
the task is to build a data structure that can support 
reporting the nearest cell in an $n \times n$ matrix containing a larger value than a given query cell (with respect to $L_1$ distance). 
They prove that this problem can be solved with encodings of size $\Theta(n^2)$ bits.

\subsection{Our results}

The 2D-RMQ encodings mentioned above leave a gap between the lower
bound of $\Omega(N\lg m)$ bits and
the upper bound of $O(N \cdot \min\{\lg N,m\})$ bits stored in a 2D-RMQ encoding.
In this work, we prove that the encoding complexity of 2D-RMQ data structures is
$\Theta(N\lg m)$ bits, i.e., we determine that  on average $\Theta(\lg m)$ bits are sufficient for each cell of $M$ to support 2D-RMQ queries.
As previously mentioned, we only consider the
encoding complexity of the problem, and a problem that remains open
from this paper is how to actually support queries efficiently,
ideally in $O(1)$ time.

We describe our encoding in three steps, incrementally improving the
space. First, in \cref{sec:components} we present an encoding using space $O(N(\lg m+\lg\lg
n))$ bits, introducing the notion of \emph{components}.
In \cref{sec:bootstrapping} we then improve this
to an $O(N\lg m\lg^{*} n)$ bits encoding by bootstrapping our first
encoding and building an $O(\lg^{*} n)$ depth hierarchical
partition of our components.
Finally, in \cref{sec:optimal} we arrive at an $O(N\lg m)$
bits encoding using a more elaborate representation of a hierarchical
decomposition of components of depth~$O(\lg n)$.
The query time of each structure is $O(N)$ and requires additional $O(N\lg N)$ bits of temporary space during the query.

\subsection{Preliminaries}

We formally define the problem and then we introduce the notation used
in the paper. The input is assumed to be an $m \times n$ matrix $M$,
where $m\le n$. We let $N=m\cdot n$.
We assume all values of the matrix $M$ to be distinct.
This can, e.g., be achieved by
ordering identical matrix values by the lexicographical ordering of
the indexes of the corresponding cells.
The $j$-th cell in row $i$ of~$M$ is denoted by $M[i,j]$,
where $1\le i\le m$ and $1\le j\le n$. For
a query range $q=[i_1..i_2]\times[j_1..j_2]$, 
where $1\leq i_1 \leq i_2 \leq m$ and $1\leq j_1 \leq j_2 \leq n$,
the query $\RMQ(q)$
reports the index $(i,j)$ of $M$ containing the minimum value in rows
$i_1,\ldots,i_2$ and columns $j_1,\ldots,j_2$, i.e.,
\[ 
  \RMQ(q)=\mathrm{argmin}_{(i,j)\in q} M[i,j]\;. 
\]
For two cells $c_1=(i_1,j_1)$ and $c_2=(i_2,j_2)$, we define $\Rect{c_1,c_2}$ to be the
minimal rectangle containing $c_1$ and $c_2$, i.e., $c_1$ and $c_2$
are at opposite corners of $\Rect{c_1,c_2}$.
We let  $\RectOpen{c_1,c_2}$ be the rectangle
$\Rect{c_1,c_2}$ \emph{excluding} the two defining corner cells $c_1$ and $c_2$, i.e., $\RectOpen{c_1,c_2} = \Rect{c_1,c_2} \setminus \{c_1, c_2\}$.
We let $A \Cup B$ denote the union of two disjoint sets $A$ and $B$, 
to emphasize that set unions are over disjoint sets.

% --------------------------------------------------------------------
\section{Tree representation}
% --------------------------------------------------------------------

The basic approach in all of our encodings is that we convert our
problem for a matrix into a tree representation problem, where
the goal is to find a tree that can be represented
within small space.

For a given matrix $M$ with $N$ cells, we will build a left-to-right ordered tree
$T$ with $N$ leaves, where each leaf of $T$ corresponds to a unique
cell of~$M$ and each internal node of $T$ has at least two children.
Furthermore, the tree should satisfy the following crucial property
to be able to support 2D-RMQ queries in $M$:

\begin{requirement}
  \label{req:query}
  For any rectangular query $q$ in $M$, consider the leaves of $T$
  corresponding to the cells in $M$ contained in $q$.  The answer to the
  query~$q$ must be the rightmost of these leaves.
\end{requirement}

The structure (topology) of any tree $T$ with $N$ leaves can be
described using $O(N)$ bits, e.g., using a parenthesis notation
(since all internal nodes are assumed to
have at least two children the tree has at most $2N-1$ nodes in total), i.e.,
the tree topology can be encoded usinbg $2(2N-1)$ bits.
From the known
lower bound of $\Omega(N\lg m)$ bits for the problem, it follows that
the main task will be to find a tree $T$ satisfying
\cref{req:query}, and where the mapping between leaves of
$T$ and the cells of $M$ can be stored succinctly.

\paragraph{Trivial encoding.}

The most trivial (not space efficient) encoding is to build a tree of depth one, where all
cells/leaves are the children of the root and sorted left-to-right in
decreasing value order. A query $q$ will consist of a subset of the
leaves, and the rightmost of these leaves obviously stores the minimal
value within~$q$, since the leaves are sorted left-to-right in decreasing order with
respect to values. To represent such a tree we store for each leaf the
index~$(i,j)$ of the corresponding cell in~$M$. The tree can be
represented by a list of $N$ indexes, which are pairs~$(i,j)$,
each requiring $\ceil{\lg m}+\ceil{\lg n}$ bits, i.e.,
the total space usage for all the $N$ pairs is $O(N\lg n)$ bits
(recall we assume $N=mn$ and~$m\leq n$).

Note that at each leaf we explicitly store the index~$(i,j)$ of the
corresponding cell in $M$, which becomes the space bottleneck of the
trivial encoding: The left-to-right ordering of the leaves
always encodes the permutation of all $N$ matrix values.
Since the permutation encodes the total order of all values in the matrix,
such a representation will require $\ceil{\lg(N!)}=\Omega(N\cdot\lg N)$ bits in the worst-case.
In all the representations in \cref{sec:components,sec:bootstrapping,sec:optimal}, 
we circumvent this bottleneck by not storing the complete total order of all matrix
values and by only storing relative positions to other (already laid
out) cells of~$M$.

% --------------------------------------------------------------------
\section{\texorpdfstring{$O(N(\lg m+\lg\lg n))$}{O(N(log m + log log n)} bits encoding}
\label{sec:components}
% --------------------------------------------------------------------

We first present a encoding using space $O(N(\lg m+\lg\lg n))$ bits,
i.e., it achieves optimal space $O(N\lg m)$ for $\lg
n=m^{O(1)}$. The idea is to build a tree~$T$ of depth two in which the
nodes $C_1,C_2,\ldots,C_k$ with depth one, from left-to-right, form a
partition of the cells of $M$.  We let $C_i$ denote both a node in $T$ and the
subset of cells in $M$ corresponding to the leaves/cells in the
subtree of $T$ rooted at~$C_i$. We call such a $C_i$ a
\emph{component}. We construct $C_1,\ldots,C_k$ incrementally from
left-to-right such that \cref{req:query} is satisfied, where the
children of $C_i$ (i.e., leaves/cells) are sorted in decreasing value
order left-to-right. We first describe how to construct $C_1$, and
then describe how to construct~$C_{i}$ given $C_1,\ldots,C_{i-1}$,
generalizing the notation and the algorithm used for constructing~$C_1$.
In the following we let $\alpha$ denote a parameter of our
construction, $1 \leq \alpha \leq N$, where the idea is to construct components~$C_i$
of at least $\alpha$ cells and at most $O(m\alpha)$ cells.
To achieve the main theorem of this section, \cref{thm:Nloglogn}, 
we set $\alpha=\ceil{\lg N}$.
\Cref{fig:loglogn} shows a detailed example of the resulting representation.

\paragraph{Constructing $C_1$.}

To construct $C_1$ we need the following notation: Two cells in $M$
are \emph{adjacent} if they share a side, i.e., $(i,j)$ is adjacent to
the (up to) four cells $(i-1,j)$, $(i+1,j)$, $(i,j-1)$ and~$(i,j+1)$.
Given a set of cells $S\subseteq M$, we define the undirected graph
$G_S=(S,E)$, where $E\subseteq S\times S$ and $(c_1,c_2)\in E$ if and
only if cells $c_1$ and $c_2$ are adjacent in $M$.

We start with $S$ being an initially empty set of cells.
We now incrementally include the
cells of $M$ in $S$ in decreasing value order.
When inserting a cell~$c$ into $S$, it creates a connected component~$C$ in the graph~$G_S$, 
containing $c$ possibly merged with some of the previous connected components in~$G_S$
containing cells adjacent to~$c$.
If~$C$ contains at least $\alpha$ cells, we terminate and let
$C_1=C$, with the leaves below~$C_1$ in~$T$ ordered left-to-right in decreasing value order.
Otherwise all connected components in $G_S$ have size $< \alpha$
and we continue adding cells to $S$.
In the example in \cref{fig:loglogn}, where$~\alpha=3$,
we terminate when $S=\{12,11,10,9,8\}$ and $G_S$ contains the two
components $\{11,9\}$ and $\{12,10,8\}$, and let component $C_1=\{12,10,8\}$ be the largest
of these two connected components.

\begin{figure}[t]
  \centering
  \begin{tikzpicture}
    \begin{scope}[yshift=11mm, yscale=0.48, xscale=0.9]
      \draw (0,0) grid (4,-3);
      \foreach \row [count=\i] in {{11/2, 4/3, 1/4, 3/3}, {9/2, 6/2, 12/1, 8/1}, {5/3, 2/3, 10/1, 7/3}} {
        \foreach \value/\component [count=\j] in \row {
          \node at (\j-0.5,-\i+0.5) {\footnotesize $\value_{\component}$};
        }
      }
    \end{scope}
    \begin{scope}[yshift=-11mm, yscale=0.48, xscale=0.9]
      \draw (0,0) grid (4,-3);
      \foreach \row [count=\i] in {{9, 4, 1, 3}, {8, 7, 12, 10}, {5, 2, 11, 6}} {
        \foreach \value [count=\j] in \row {
          \node at (\j-0.5,-\i+0.5) {\footnotesize $\value$};
        }
      }
    \end{scope}
    \begin{scope}[yscale=1, yshift=2mm, xshift=-28mm]
      \foreach \name/\x/\y/\label in {root/0/0.5/, C1/-2/-1/C_1, C2/-0.8/-1/C_2, C3/0.75/-1/C_3} {
        \node[draw,circle,inner sep=2pt,label={right:\footnotesize $\label$}] (\name) at (10+\x, \y) {};
      }
      \foreach \name/\x/\y/\label in {12/-2.35/-2/, 10/-2/-2/, 8/-1.65/-2/, 11/-1.15/-2/, 9/-0.8/-2/, 6/-0.45/-2/, 7/.05/-2/, 5/0.4/-2/, 4/0.75/-2/, 3/1.1/-2/, 2/1.45/-2/, 1/1.95/-1/C_4} {
        \node[draw,inner sep=3pt,label={below:\tiny $\name$},label={right:\footnotesize $\label$}] (\name) at (10+\x, \y) {};
      }
      \draw (12)--(C1)--(10);
      \draw (8)--(C1)--(root)--(C2)--(11);
      \draw (9)--(C2)--(6);
      \draw (1)--(root)--(C3)--(7);
      \draw (5)--(C3)--(4);
      \draw (3)--(C3)--(2);
    \end{scope}
    \begin{scope}[xshift=11cm,yshift=5mm,xscale=0.6,yscale=0.75]
      \foreach \x/\component in {0/C_1, 1/C_2, 2.75/C_3, 4.5/C_4}
        \node[above] at (\x, -0.6) {\footnotesize $\component$};
      \foreach \value/\x/\y in {8/0/-1, 12/0/-2, 10/0/-3, 6/1/-1, 9/1/-2, 11/1/-3, 7/2/-2, 3/2/-3, 2/2.75/-1, 5/2.75/-2, 4/3.5/-2, 1/4.5/-1}
        \node (\value) at (\x,\y) {\tiny $\value$};
      \draw (8)--(12)--(10);
      \draw (6)--(9)--(11);
      \draw (3)--(7)--(2)--(5);
      \draw (2)--(4);
      \node[right] at (4.8,-0.95) {\small anchors};
    \end{scope}
    \node[below] at (1.8, -0.35) {Input matrix $M$};
    \node[below] at (1.8, -2.55) {Decoded matrix $M'$};
    \node[below] at (7.2, -2.4) {Tree $T$};
    \node[below] at (12.5, -2) {Spanning trees};
  \end{tikzpicture}
  \\[3ex]
  \newcommand{\UB}[3][l1D1r]{\raisebox{-.5ex}{\makebox[0pt][l]{$\aunderbrace[#1]{\hspace{#2}}_{\text{\begin{minipage}[c]{#2}\centering\small #3\end{minipage}}}$}}}
  \newcommand{\OB}[3][L1U1R]{\raisebox{2ex}{\makebox[0pt][l]{\small$\aoverbrace[#1]{\hspace{#2}}^{\text{\small #3}}$}}}
  \UB{1em}{\clap{$m\;n$}} 3.4.%
  \UB{10.1em}{\clap{\parbox{10em}{\centering structure of $T$ and \\ spanning trees}}}%
  (\OB{2.4em}{$C_1$}((()))\OB{2.4em}{$C_2$}((()))\OB{4em}{$C_3$}((())()())\OB[U]{1em}{$C_4$}()).%
  \UB{2.9em}{\clap{\parbox{10em}{\centering anchor \\ positions}}}%
  7.5.9.2.%
  \UB{11.1em}{\clap{spanning tree edges}}%
  \OB{2.9em}{$C_1$}L1.L2.%
  \OB{2.9em}{$C_2$}L1.L0.%
  \OB{5.9em}{$C_3$}R2.L0.L2.L0.%
  \UB{6em}{\clap{local cell ranks}}%
  \OB{0em}{$C_1$}1.0.%
  \OB{0em}{$C_2$}0.1.%
  \OB{3.2em}{$C_3$}3.0.2.1 \\[1ex]
  Representation of $M$
  \\[4ex]
  {\small
  \UB{1.9em}{$m$}0111%
  \UB{2.9em}{$n$}001001%
  \UB{12.9em}{$T$}\underline{1}\OB{2.9em}{$C_1$}\underline{1}11000\OB{2.9em}{$C_2$}111000\OB{4.9em}{$C_3$}1110010100\OB[U]{0.9em}{$C_4$}1\underline{00}%
  \UB{7.9em}{\clap{anchor positions}}\OB{1.9em}{$C_1$}1110\OB{1.9em}{$C_2$}1010\OB{1.9em}{$C_3$}1001\OB{1.9em}{$C_4$}0100%
  \UB{11.9em}{spanning tree edges}\OB{2.9em}{$C_1$}010001\OB{2.9em}{$C_2$}010000\OB{5.9em}{$C_3$}101000001000%
  \UB{5.9em}{\clap{local cell ranks}}\OB[U]{0.9em}{$C_1$~}1\underline{0}\OB[U]{0.9em}{~$C_2$}0\underline{1}\OB{3.9em}{$C_3$}110001\underline{10}
  }
  \\[1ex]
  Binary encoding of $M$
  \caption{Construction of $C_1,\ldots,C_4$ for a $3 \times 4$ matrix~$M$
    and $\alpha=3$: (Top-left) the input matrix~$M$ with subscripts being
    component numbers, and the matrix $M'$ with identical 2D-RMQ query answers obtained by filling the cells corresponding to the leaves of $T$ right-to-left with increasing integers. (Top-center) In the tree~$T$ the leaves are labeled
    with the corresponding values of the cells in~$M$.  (Top-right) the spanning
    trees for components $C_1,\ldots,C_4$ are shown. In the  (middle row)
    the logical representation of $M$ with ``.'' included for readability.
    (Bottom) the final binary encoding.
    The underlined bits can be omitted from the encoding, 
    since the encoding of the structure of $T$ for $N\geq 2$ always starts with two 1-bits and all bits after the $N+1$st 1-bit are 0-bits,
    and the last local rank for each component is uniquely determined from the other local ranks.}
  \label{fig:loglogn}
\end{figure}

We first prove an upper bound on the size of the constructed component~$C_1$.
By construction the size of $C_1$ is at least $\alpha$.

\begin{lemma}
  \label{lem:C1-size}
  $\alpha \le |C_1| \le 4\alpha-3$.
\end{lemma}

\begin{proof}
  Let $S$ be the final set in the construction process of $C_1$, such
  that $S$ contains a connected component of size at least $\alpha$.
  Before inserting the last cell $c$ into $S$, all connected
  components in~$G_{S\setminus\{c\}}$ have size at most $\alpha-1$. Since
  $c$ is adjacent to at most four cells, the degree of $c$ in $G_S$ is
  at most four, i.e., including $c$ in $S$ can at most join four
  existing components in $G_{S\setminus\{c\}}$. It follows that the
  component $C_1$ in $G_S$ containing $c$ contains at most
  $1+4(\alpha-1)$ cells.
\end{proof}

Next we will argue that the partition of $M$ into $C_1$ and
$R_1=M\setminus C_1$ ($R_1$ will be the leaves to the \emph{right} of $C_1$ in
$T$) supports \cref{req:query}, i.e., for any query rectangle~$q$
that overlaps both with $C_1$ and $R_1$ there is a cell $c\in q\cap
R_1$ with a smaller value than in all cells in $q\cap C_1$, implying that the
answer is not in $C_1$ and will be in a leaf to the right of $C_1$ in $T$.
Since by construction all values in~$R_1\setminus S$ are smaller than
all values in $S\supseteq C_1$, it is sufficient to prove that there
exists a $c\in (q\cap R_1)\setminus S$.
In the example in \cref{fig:loglogn}, for $q=[2..3]\times[3..4]$
(containing $\{12,8,10,7\}$) $c=(3,4)$ (containing~7) is such a cell
not yet added to $S$ when $C_1$ has been identified.

\begin{lemma}
  \label{lem:C1-req}
  For a query $q$ with $q\cap C_1\neq\emptyset$ and $q\cap
  R_1\neq\emptyset$, there exists a cell $c\in (q\cap R_1)\setminus S$.
\end{lemma}

\begin{proof}
  Assume by contradiction that $q\subseteq S$. Then each cell in $q$
  is either in $C_1$ or in $S\setminus C_1$, and by the requirements
  of the lemma and the assumption $q\subseteq S$, there exists at
  least one cell in both the sets $q\cap C_1$ and $(q\cap S)\setminus
  C_1$. Since each cell in $q$ belongs to one of these sets, there
  must exist two adjacent cells $c_1$ and $c_2$ in $q$ such that
  $c_1\in q\cap C_1$ and $c_2\in (q\cap S)\setminus C_1$. But since
  $c_1$ and $c_2$ are adjacent, both in $S$, and $c_1\in C_1$, then
  $c_2$ must also be in $C_1$ which is a contradiction.
\end{proof}

\paragraph{Constructing $C_i$.}

Given the construction of $C_1$, we now describe a generalized algorithm how to
construct $C_i$ given $C_1,\ldots,C_{i-1}$ have already been
constructed. To construct $C_i$ we let $L_i=C_1\Cups C_{i-1}$ 
($L_i$ will be the leaves to the left of $C_i$ in $T$ 
which act as neutral ``$+\infty$'' values when constructing $C_i$).
We generalize the notion of adjacency of cells to $L$-\emph{adjacency}, where $L=L_i$ is a subset of the cells of the matrix:

\begin{definition}
  Given a subset~$L$ of the cells in a matrix~$M$, two cells $c_1$ and $c_2$ in
  $M\setminus L$ are $L$-\emph{adjacent} if and only if
  $\RectOpen{c_1,c_2}\subseteq L$.
\end{definition}

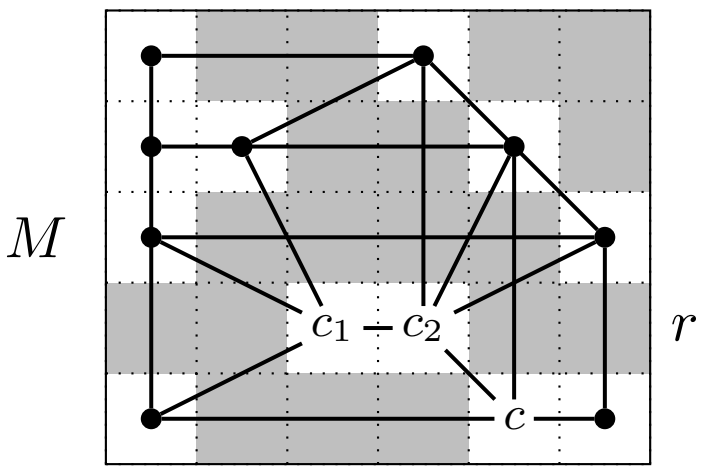
\begin{figure}[t]
  \centering
  \begin{tikzpicture}[scale=0.6]
    \foreach \i/\j in {1/2, 1/3, 1/5, 1/6, 2/3, 2/4, 2/6, 3/2, 3/3, 3/4, 3/5, 4/1, 4/2, 4/5, 4/6, 5/2, 5/3, 5/4}
      \fill[black!25] (\j-1,5-\i) rectangle ++(1, 1);
    \foreach \i/\j in {1/1, 1/4, 2/1, 2/2, 2/5, 3/1, 3/6, 5/1, 5/6}
      \node[draw,circle,fill=black,inner sep=1.25] (\i\j) at (\j-0.5, 5.5-\i) {};
    \foreach \i/\j/\label in {4/3/c_1, 4/4/c_2, 5/5/c}
      \node[inner sep=1.5] (\i\j) at (\j-0.5, 5.5-\i) {\footnotesize $\label$};
    \foreach \u/\v in {11/14, 11/51, 14/22, 14/44, 14/36, 21/25, 22/43, 25/44, 25/55, 31/36, 31/43, 36/44, 36/56, 43/44, 43/51, 44/55, 51/55, 55/56}
      \draw[line width=0.75] (\u) -- (\v);
    \draw[dotted] (0,0) grid (6,5);
    \draw (0,0) rectangle (6,5);
    \node[left] at (-0.2, 2.5) {$M$};
    \node[right] at (6, 1.5) {$r$};
  \end{tikzpicture}
  \caption{The edges of $\G{M\setminus L}{L}$.
    The cells of $L$ are shown as gray.
    Edges are between $L$-adjacent cells.}
  \label{fig:Ledges}
\end{figure}

Given a set $S\subseteq M\setminus L$,
we define the undirected graph $\G{S}{L} = (S,E)$, where $(c_1,c_2)\in
E$ if and only if $c_1$ and $c_2$ are $L$-adjacent.
See \cref{fig:Ledges} for an example of edges defined by $L$-adjacency.
Note that the adjacency definition used to construct $C_1$ is equivalent to
$\emptyset$-adjacency, i.e., $G_S=\G{S}{\emptyset}$.

\begin{lemma}
  \label{lem:degreeL}
  All nodes in a graph $\G{S}{L}$ have degree at most $2m$.
\end{lemma}

\begin{proof}
  Let $\G{S}{L}=(S,E)$. Consider a cell $c\in S$. For any row $r$,
  there exists at most one cell $c_1\in S$ in row $r$ to the left of
  $c$ (or immediately above $c$ in row~$r$), such that $(c,c_1)\in E$. Otherwise
  there would exist two cells $c_1$ and $c_2$ in $S$ to the left of
  $c$ in row $r$, where $c_1$ is to the left of $c_2$ (see
  \cref{fig:Ledges}).  But then $c_2\in\Rect{c,c_1}$, i.e., $c$
  and $c_1$ would not be $L$-adjacent and $(c,c_1)\notin E$. It
  follows that for any row, at most one cell to the left of $c$ and
  (symmetrically) one cell to the right of $c$ can have an edge to $c$
  in~$\G{S}{L}$.
\end{proof}

The algorithm for constructing $C_1$ now generalizes as follows to
$C_i$ for $i\geq 2$: Start with an empty set~$S$. Consider the cells in $M\setminus
L_i$ in decreasing value order and add the cells to $S$ until the
largest connected component~$C$ of the graph~$\G{S}{L_i}$ has size at least
$\alpha$ (or until all cells in $M\setminus L_i$ have been added to~$S$). 
We let $C_i=C$. Note that with $L_1=\emptyset$ this algorithm is
exactly the algorithm for computing~$C_1$.  
\Cref{fig:loglogn} illustrates an example of the resulting partition of a $3\times 4$ matrix
for $\alpha=3$.
In the following we let $S_i$ denote the set $S$ when $C_i$ has been identified, i.e.,
$C_i \subseteq S_i \subseteq M \setminus L_i$.

The following two lemmas generalize \cref{lem:C1-size,lem:C1-req} for $C_1$ to $C_i$.

\begin{lemma}
  \label{lem:sizeCi}
  $|C_i|\leq m(\alpha-1)+\alpha\le 2m\alpha$ for $1 \leq i \leq k$.
\end{lemma}

\begin{proof}
  When constructing $C_i$, the last cell $c$ added to $S$ is in $C_i$ and by
  \cref{lem:degreeL} has degree at most~$2m$ in $\G{S}{L_i}$, and
  before adding $c$ to $S$ all components in $\G{S}{L_i}$ had size at most $\alpha-1$,
  it follows that $|C_i|\leq1+2m(\alpha-1)\leq 2m\alpha$. The bound
  can be improved to $1+(m+1)(\alpha-1)=m(\alpha-1)+\alpha\leq 2m\alpha$
  by observing that adding $c$
  can at most join $m+1$ existing components: if $c$ is adjacent to
  two cells $c_1$ and $c_2$ in the same row, one in a column to the
  left and one in a column to the right of $c$, then $c_1$~and~$c_2$
  must be $L_i$-adjacent, provided $c$ is not in the same row as
  $c_1$ and $c_2$, i.e., $c_1$ and $c_2$ were already in the same
  component before adding~$c$ to~$S$.
\end{proof}

We next prove the generalization of \cref{lem:C1-req} to $C_i$.
Recall that $L_i=C_1\Cups C_{i-1}$ is the union of the components
to the left of $C_i$, and let
$R_i=M\setminus (C_1\Cups C_i)$ be the set of cells of $M$ that
eventually will be to the right of $C_i$ in $T$. The following lemma
states that if a query~$q$ contains one cell from $C_i$ and one cell from $R_i$,
then there exists a cell $c\in q\cap R_i$ in the query range
with smaller value than all values in $C_i$.
Otherwise $q\subseteq L_i\Cup C_i$.
It is sufficient to show that there exists a cell~$c\in (q\cap R_i)\setminus S_i$, 
since by construction all values in
$R_i\setminus S_i$ are smaller than $\min(S_i)\le\min(C_i)$.

\begin{lemma}
  \label{lem:reqCi}
  For a query $q$ with $q\cap C_i\neq\emptyset$ and $q\cap
  R_i\neq\emptyset$, there exists a $c\in (q\cap R_i)\setminus S_i$.
\end{lemma}

\begin{proof}
  Assume by contradiction that $(q\cap R_i)\setminus S_i=\emptyset$. Then
  $q\subseteq S_i\Cup L_i=C_i \Cup (S_i\setminus C_i) \Cup L_i$.  By the
  requirement of the lemma and the assumption $(q\cap R_i)\setminus
  S_i=\emptyset$, there exist $c_1\in q\cap C_i$ and $c_2\in (q\cap
  S_i)\setminus C_i$. We will now show that $c_1$ and $c_2$ are connected
  in $\G{S_i}{L_i}$ (not necessarily by a direct edge), i.e., $c_1$ and
  $c_2$ are both in $C_i$, which is a contradiction.

  We construct a path from $c_1$ to $c_2$ in $\G{S_i}{L_i}=(S_i,E)$ as
  follows, where all cells on the path will be in
  $\Rect{c_1,c_2} \subseteq q$.
  By $q \subseteq S_i\Cup L_i$ and $\Rect{c_1,c_2} \subseteq q$, we have $\Rect{c_1,c_2} \subseteq S_i \Cup L_i$.
  If $\RectOpen{c_1,c_2}\subseteq L_i$, then
  $c_1$ and $c_2$ by definition are $L_i$-adjacent, and we are done. Otherwise let
  $c_3\in S_i\cap\RectOpen{c_1,c_2}$ be a cell
  where $\RectOpen{c_1,c_3}$
  contains no cell from~$S_i$. Therefore, $c_1$ and
  $c_3$ are $L_i$-adjacent, i.e., $\RectOpen{c_1,c_3}\subseteq L_i$ and $(c_1,c_3)\in E$. By applying this
  construction recursively on the smaller rectangle $\Rect{c_3,c_2}$
  between $c_3$ and $c_2$, we construct a path
  from $c_1$ to $c_2$ in $\G{S_i}{L_i}$, arriving at the contradiction
  that $c_2\in C_i$.
\end{proof}

\paragraph{Encoding.}

We now describe how to encode the tree $T$
such that we can decode~$T$ and answer a query.
An example is shown in \cref{fig:loglogn}.
For each connected component~$C_i$ we store a \emph{spanning tree} $\mathcal{S}_i$, 
such that $\mathcal{S}_i$ consists of a subset of the edges that were joining
different smaller connected components while including new cells into~$S$. 
We root $\mathcal{S}_i$ at the cell with smallest value in~$C_i$.
We denote this node the \emph{anchor} of the component.

Furthermore it is crucial that when we encode $C_i$ we have already encoded 
(and can decode) what are the cells of $L_i = C_1 \Cups C_{i-1}$.
Crucial to our representation of $C_i$ is that we can space efficiently
represent edges in $\G{S}{L_i}$.
Assume we know the indexes of all cells in $L_i$ and the index of
a cell $c_1$ in $C_i$.
If there is an edge from $c_1$ to
$c_2$ in $\G{S}{L_i}$, i.e., $c_1$ and $c_2$ are $L_i$-adjacent, then to
navigate from $c_1$ to $c_2$ it is sufficient to store what row $c_2$
is stored in, and if $c_2$ is to the left (L) or right (R) of $c_1$
(if they are in the same column,
then we arbitrarily define $c_2$ to be to the left of $c_1$).
This is sufficient,
since we only have to move vertically from $c_1$ to the row of~$c_2$ and then
move in the left or right direction until we find the first cell not in $L_i$
(here it is crucial for achieving our space bounds that we do not
need to store the number of columns moved over). It follows that a
directed edge from $c_1$ to $c_2$ identifying the cell $c_2$ can be
stored using $1+\ceil{\lg m}$ bits, provided we know where the cell
$c_1$ and the cells of $L_i$ are.

The representation consists of the following five parts (see
\cref{fig:loglogn} for a detailed example of the representation):

\begin{itemize}
\item
  The encoding starts with the encoding of $m$ followed by the encoding of $n$ 
  using $2\ceil{\lg m}$ and $2\ceil{\lg n}$ bits respectively, 
  by storing $m$ (and $n$ similarly) as $\ceil{\lg m}-1$ zeros followed by a one, 
  i.e., a unary encoding of the number of bits $\ceil{\lg m}$ in $m$, 
  followed by the binary representation of $m$ using $\ceil{\lg m}$ bits 
  (we assume the bits appear in increasing order of significance).
\item
  We then store the structure of the spanning trees 
  for $C_1,\ldots,C_k$ as one big tree
  with a super-root above the roots/anchors of the spanning trees.
  The tree has $N+1$ nodes and is encoded in parenthesis notation using $2(N+1)$ bits. 
  This simultaneously encodes the number of components, the size of each component, 
  and for each component the tree structure of the spanning tree.
\item 
  The \emph{global index} of the anchors for each of the components $C_1,\ldots,C_k$, where
  we enumerate the cells of $M$ by $0,\ldots,N-1$ row-by-row, top-down and
  left-to-right; requires $k\ceil{\lg N}$ bits.
\item 
  For each of the components $C_1,\ldots,C_k$, we traverse the
  spanning tree in a depth-first traversal,
  giving us an unambiguous enumeration of the nodes in a component.
  For each edge $(c_1,c_2)$ of
  the spanning tree for a component $C_i$, where $c_1$ is the parent
  of $c_2$, we store a bit L/R and the row~$r$ of $c_2$. Note that the
  representation ensures that the cells of $L_i=C_1\Cups
  C_{i-1}$ are previously identified, which is required to identify $c_2$ in row $r$. Since there
  are $N-k$ edges in total in the $k$ spanning trees, we have that the
  edges in total require $(N-k)(1+\ceil{\lg m})$ bits.
\item
  For each component~$C_i$ with $|C_i|\geq 3$ we store the local ranks of the cells in the
  component~$C_i$. Since the anchor of $C_i$ is the cell with
  smallest value in $C_i$, i.e., it has rank zero, we do not have to
  store its rank 
  (for components with $|C_i|=2$ the anchor of the component stores the smallest value 
  and the only other cell stores the largest value in the component, 
  so no rank information needs to be stored).
  For the remaining nodes in $C_i$ we store their ranks minus one, 
  i.e., an integer in the range $0,\ldots,|C_i|-2$, using $\ceil{\lg (|C_i|-2)}$ bits.
  We list the ranks in the same order as the cells are
  reached in the depth-first traversal of the spanning trees.
  Since the spanning tree identifies exactly the cells in $C_i$ and
  $|C_i|\le 2m\alpha$ (by \cref{lem:sizeCi}),
  in total at most $N\ceil{\lg(2m\alpha)}$ bits are required to store the local ranks.
\end{itemize}

\begin{lemma}
  The encoding of $T$ requires $O(N(\lg m+\frac{\lg N}{\alpha}+\lg\alpha))$ bits.
\end{lemma}

\begin{proof}
  From the above discussion we
  have that the total space usage in bits is
  \[
    2\ceil{\lg m}
  + 2\ceil{\lg n}
  + 2(N+1)                  % structure of spanning trees
  + k\ceil{\lg N}           % anchor of each component
  + (N-k)(1+\ceil{\lg m})   % edge representation
  + N\ceil{\lg(2m\alpha)}   % local index for each leaf
  \;.
  \]
  For all $C_i$ we have $\alpha\leq |C_i|\leq 2m\alpha$, except for
  the last component $C_k$, where we have $1\leq |C_k|\leq
  2m\alpha$. It follows that $k\leq \ceil{N/\alpha}$, and the bound
  stated in the lemma follows.
\end{proof}

Setting $\alpha=\ceil{\lg N}$ and using $m\leq n$, i.e., $\lg N=\lg(mn)\le 2\lg
n$, we get the following space bound.

\begin{theorem}
  \label{thm:Nloglogn}
  For an $m \times n$ matrix, where $m \leq n$, there exists a 2D-RMQ encoding of size $O(N(\lg m+\lg\lg n))$ bits.
\end{theorem}

\paragraph{Queries.}

We next describe how to answer 2D-RMQ query~$q$ in time~$O(N)$ using our encoding. It should be noted that the following approach makes an explicit decoding of~$T$ using space $O(N)$ bits and should therefore only be viewed as a proof of concept for our encoding.

The general idea is to find the rightmost leaf of $T$
contained in the query~$q$.
We decode the components from left-to-right,
and for each component identify all cells and their local ranks,
keeping track of the lowest ranked cell (i.e., the rightmost cell in $T$)
contained in the query~$q$.

We first decode $m$ and $n$, and compute the number of components~$k$, and their sizes
$|C_1|,\ldots,|C_k|$ by scanning the parenthesis
representation of $T$ from left-to-right.
Given this, the locations of the remaining fields in the encoding are uniquely given.

To decode a component $C_i$, we need to be able to efficiently find $L_i$-adjacent cells.
For this reason we maintain for each row of $M$ a succinct
interval-union-find structure of~\cite{GabowTarjan85}, supporting
find queries in worst-case $O(1)$ time and union operations in amortized $O(1)$ time,
using space $O(N)$ bits.
An interval consists of a cell not in~$L_i$, followed by all the adjacent cells to the right that are in~$L_i$.
Using the find-operation on the interval-union-find structure for row~$r$, we can find the first cell to the left or right of a cell $M[r,j]$ that is not contained in~$L_i$ in worst-case $O(1)$ time.

We decode component by component. A component $C_i$ is anchored according to the
index of the anchor encoded in the representation of~$M$.
Finally, the decoding of component $C_i$ follows the depth-first spanning tree traversal using the representation of~$M$ identifying
the indices of the cells in~$M$ and their rank in $C_i$.
We turn $L_i$ into $L_{i+1}$, by marking a cell in $C_i$ being in $L_{i+1}$ by using the union-operation
on the cell and its left neighbor cell in amortized $O(1)$ time.

The total query time becomes $O(N)$ and the total space usage by the query is $O(mn)=O(N)$ bits, since the $m$ union-find structures each requires space $O(n)$ bits.

% --------------------------------------------------------------------
\section{\texorpdfstring{$O(N\lg m\lg^{*} n)$}{O(N log m log* n)} bits encoding}
\label{sec:bootstrapping}
% --------------------------------------------------------------------

Next we describe how to recursively apply the
$O(N(\lg m+\lg\lg n))$ bit space encoding of \cref{sec:components} to arrive at 
an encoding using $O(N\lg m\lg^{*} n)$ bits, where
$\lg^{*}n=\min\{ i \mid \lg^{(i)} n\leq 1 \}$,
$\lg^{(0)} n=n$, and
$\lg^{(i+1)} n=\lg(\lg^{(i)} n)$.

We construct a tree $T$, now of depth $K=\lg^* N$
(\cref{sec:components} corresponded to the case $K=1$). The
root of $T$ represents a problem of size $N_0=N$ where we apply the partitioning
algorithm of \cref{sec:components} with $\alpha=\ceil{\lg N_0}$,
resulting in subcomponents $C_1,C_2,C_3,\ldots$ each of size at most
$N_1=2m\ceil{\lg N_0}$ by \cref{lem:sizeCi}.
Each $C_i$ is now recursively partitioned.
We let $N_\ell$ be an upper bound on the size of
a component $C$ at level $\ell$ in the recursion.
When constructing the partition of $C$ into $C_1, C_2, C_3, \ldots$, we initially for 
the first subcomponent~$C_1$ let
$L_1=M\setminus C$, i.e., all cells outside $C$ act as neutral
``$+\infty$'' values for the partition inside~$C$.
Note that $L$ includes all cells that will be the leaves of $T$ to both the left and right of $C$.
When constructing $C_i$ we let $L_i=(M\setminus C) \Cup C_1 \Cups C_{i-1}$.
The
component $C$ is partitioned as in \cref{sec:components} with
$\alpha=\ceil{\lg N_\ell}$ into components of size at most
$N_{\ell+1}=2m\ceil{\lg N_\ell}$ (by \cref{lem:sizeCi}).  
A special case is when $|C|\leq
N_{\ell+1}$, where we skip the partitioning of $C$ at this level of the
recursion (to avoid creating degree one nodes in $T$).
Finally, each component~$C$ at level $K$ contains at most $N_K$ cells.
The cells of $C$ become children (leaves) of the node representing~$C$ in~$T$, and they are ordered
left-to-right by decreasing value.

By induction we prove $N_\ell\le 2m\lg^{(\ell)} N+12m\lg m$.
For $\ell=0$ we have $N_0=N=mn=m\lg^{(0)} n \leq 2m\lg^{(0)} N$ and the bound is
true. Otherwise, for $1\leq \ell\leq K$ we have
\begin{eqnarray*}
N_{\ell} & \le & 2m\ceil{\lg N_{\ell-1}} \quad \mbox{(by \cref{lem:sizeCi} and $\alpha=\ceil{\lg N_{\ell-1}}$)} \\
& \le & 2m\ceil{\lg(2m\lg^{(\ell-1)} N+12m\lg m)} \quad \mbox{(induction hypothesis)} \\
& \le & 2m\ceil{\lg((2m+12m\lg m)\lg^{(\ell-1)} N)} \quad
\mbox{(since $\lg^{(\ell-1)} N\geq 1$ for $\ell\leq\lg^* N$)} \\
& \le & 2m\lg^{(\ell)} N + 2m\lg(2m+12m\lg m)+2m \\
& \le & 2m\lg^{(\ell)} N + 12m\lg m \quad \mbox{(for $m\geq 2$)}\;,
\end{eqnarray*}
and the bound is also true.
We can replace the additive term $12m\lg m$ in the upper bound on $N_\ell$ by any function $f(m)$ satisfying $2m\lg(2m+f(m))+2m \leq f(m)$, i.e., we must have $f(m)=\Omega(m\lg m)$.

\paragraph{Encoding.}

The tree $T$ is an ordered tree with depth $K$, with $N$ leaves
corresponding to the cells of the matrix~$M$, and each internal node corresponds to a
component where the children are a partition of the component.
Since the internal nodes of $T$ have at least two children, $T$ has at most $2N-1$ nodes.

Our encoding consists of five parts. The first part describes the structure of the tree $T$ and
how the components are broken into subcomponents (but without information which cells are the leaves). 
The next three parts encode which cells belong to the individual components and consists of the anchor cells of the components, the spanning trees of thee components, and the edges of the spanning trees.
The last part contains the total order of the cells within each component at level $K$. The two last parts give us the order of the cells at the leaves of~$T$ from left-to-right.
The details are as follows.

\begin{itemize}
\item
  First we store $m$ and $n$ using $2\ceil{\lg m}$ and $2\ceil{\lg n}$ bits, respectively, 
  followed by a parenthesis representation of $T$ requiring at most $2(2N-1) \leq 4N$
  bits. This encoding allows us to compute the sizes of all components and recursive subcomponents.
\item
  For each internal node $C_i$ of $T$ in depth first order, we store
  the \emph{local index} of the anchor of the spanning tree for component $C_i$ as follows. 
  Let $C_i$ be at level~$\ell$ and $C$ the parent of $C_i$ at level~$\ell-1$ in $T$. 
  We enumerate all cells in
  $C$ row-by-row, top-to-bottom and left-to-right by $0,\ldots,|C|-1$ and store
  the index of the anchor of~$C_i$ among these cells. Since $|C|\leq N_{\ell-1}$, this
  index requires $\ceil{\lg|C|}\leq \ceil{\lg N_{\ell-1}}$ bits.  The total number of
  internal nodes in $T$ resulting from the partition at depth $\ell$ in
  the recursion is at most $2N/\ceil{\lg N_{\ell-1}}$,
  since $\alpha=\ceil{\lg N_{\ell-1}}$ and at least half of
  the components in the partition contain at
  least $\alpha$ cells. It follows that to
  store the anchors we require at most $2N/\ceil{\lg N_{\ell-1}}\cdot \ceil{\lg N_{\ell-1}}=2N$ bits at each level of the
  recursive partition, i.e., in total at most $2NK$ bits.
\item
  For each internal node $C_i$ of $T$ in depth first order, we store
  a parenthesis representation of the structure of the spanning tree
  for the component $C_i$ in $\G{C_i}{L_i}$
  using $2|C_i|$ bits. Each cell $c$ of $M$
  corresponds to a leaf of $T$ and is a node in the spanning
  tree of each internal node on the path from the leaf to the root of~$T$,
  except for the root, i.e., a cell~$c$ is in at most $K$ spanning
  trees. It follows that the parenthesis representation of the
  spanning trees requires at most $2NK$ bits.
\item
  For each internal node $C_i$ of $T$ in depth first order, we store
  the edges of the spanning tree of $C_i$ in $\G{C_i}{L_i}$ in a depth first traversal of
  the spanning tree edges, as in \cref{sec:components}, using a single bit to indicate left or right and $\ceil{\lg m}$ bits to indicate the row of the $L_i$-adjacent cell.
  Each edge requires $1+\ceil{\lg m}$ bits.
  Since there are less than $N$ spanning tree edges for each level of
  $T$, the total number of spanning tree edges is bounded by $NK$,
  i.e., total space at most $NK(1+\ceil{\lg m})$ bits for the spanning tree edges.
\item
  For each leaf of $T$ with parent $C$ we store the local index
  of the cell corresponding to the leaf among the up to $N_K$ cells in~$C$ as in \cref{sec:components}, using $\ceil{\lg(|C_i|-2)} \leq \ceil{\lg N_K}$ bits per leaf. 
  The total space for all leaves is at most $N\ceil{\lg N_K}$ bits.
\end{itemize}

The total number of bits required becomes 
$2\ceil{\lg m}+2\ceil{\lg n}+4N+2NK+2NK+NK(1+\ceil{\lg m})+N\ceil{\lg N_K}=O(NK\lg m)$ bits,
since $N_k \leq 2m\lg^{(K)} N + 12m\lg m=2m\lg^{(\lg^*  N)} N + 12m\lg n=O(m\lg m)$.  
Since $n \leq N \leq n^2$, we have $K=\lg^{*} N=\Theta(\lg^{*} n)$ and get the following theorem.

\begin{theorem}
  There exists a 2D-RMQ encoding using $O(N\lg m\lg^{*} n)$ bits.
\end{theorem}

\paragraph{Queries.}

To answer a 2D-RMQ query $q$ in $O(N)$ time the basic idea is to identify the cells of all components that are children of the root of $T$, 
and find the rightmost component~$C_i$ intersected by the query~$q$. 
Having identified $C_i$ and all the cells of $M$ belonging to $C_i$, we recurse on $C_i$ to answer the query~$q$.

The details of a query are as follows. 
We first decode~$m$ and $n$, and scan the parenthesis encoding of~$T$ and reconstruct the structure of~$T$. 
This reveals the sizes of all recursive components and uniquely identifies the locations in the encoding of all bits encoding a component.
Next we identify the anchor cells for $C_1,\ldots,C_k$ 
(at the root of $T$ local indexes can easily be converted to global indexes since we enumerate all cells of $M$)
and scan the parenthesis representation of the spanning trees for the components $C_1,\ldots,C_k$ below the root.
As in \cref{sec:components}, for each row of~$M$ a succinct interval-union-find structure
can be used to identify the cells contained in $C_1,\ldots,C_k$ in $O(N)$ time from the edge encodings.
In the recursion we can identify the cells of a component $C_i$ that is a child of a component~$C$ 
(not equal to the root of~$T$), 
if we have already identified the cells of $C$ and the left siblings $C_1,\ldots,C_{i-1}$ of $C_i$,
i.e., we know $L_i=(M\setminus C)\Cup C_1\Cups C_{i-1}$.
We store the indexes of all cells in $C\setminus L_i = C_i \Cups C_k$ 
in a balanced binary search tree sorted lexicographically by index, and augmented with information for order statistics queries. 
Using order statistics queries on the search tree we can map the local indexes of all anchor points of the children of $C$ to global indexes in $O(\lg |C|)$ time per anchor.
Next we read the parenthesis representation of the spanning structure of each $C_i$, and for each child~$C_i$ from left-to-right, read the edge encodings and decode them as done at the root of~$T$, except that we use the search tree to navigate to the next cell in a row in logarithmic time. After having decoded all cells of $C_i$, the cells of~$C_i$ are removed from the search tree.
The total time for decoding the child components of $C$ becomes $O(|C|\lg|C|)$. By scanning the cells of the child components of~$C$, we can identify the rightmost child $C_i$ intersecting the query, which is the child to recurse on.
For the single component at the bottom of the recursion
we identify the permutation of the cells
from the local indexes in the encoding
by sorting the local indexes in $O(N_K\lg N_K)$ time.

The total time for a query becomes $O(N+\sum_{\ell=1}^K N_{\ell}\lg N_{\ell})=O(N)$.
The space usage of a query is as in \cref{sec:components} dominated by the space usage of the interval union-find-structures, i.e., $O(N)$ bits in total.

% --------------------------------------------------------------------
\section{\texorpdfstring{$O(N\lg m)$}{O(N log m)} bits encoding}
\label{sec:optimal}
% --------------------------------------------------------------------

The $O(N\lg m\lg^* n)$ bits encoding of \cref{sec:bootstrapping} can be
viewed as a top-down recursive representation, where we have a representation
identifying all the cells of $M$ in a component $C$ \emph{before} representing the
recursive partition of $C$, and where each subcomponent $C_i$ of $C$ is identified
using a spanning tree local to $C$, 
essentially requiring $\Theta(\lg m)$ bits per cell for each level of the recursion.  

In this section we improve the total
space to $O(N\lg m)$ bits by adopting a bottom-up representation,
such that the representation of a component $C$ is essentially the concatenation of the
representations of its subcomponents $C_1,\ldots,C_k$, plus information
about the relative placements of the $C_i$ components
to the components to the left of $C_i$ in the hierarchical decomposition tree~$T$
(details in the section below on the encoding; an example is illustrated in \cref{fig:optimal-encoding}).  
We first describe
how to construct a hierarchical decomposition $T$ of a matrix $M$ 
by recursively applying the procedure Partition in \cref{fig:partition}
and then describe how to use $T$ and its properties to arrive at an asymptotic space-optimal  
encoding.

\paragraph{Hierarchical decomposition.}

We construct the hierarchical decomposition tree $T$ top-down as follows. Let $C$ the current node of $T$
where we want to identify its children $C_1,\ldots,C_k$.  Initially
$C$ is the root of $T$ covering all cells of $M$. 
We call the procedure Partition in
\cref{fig:partition} with $C$ and
an integer parameter $\alpha$
 to identify subcomponents $C_1,\ldots,C_k$ of size at least $\alpha$, where $1 \leq \alpha \leq |C|$.
If the call only results in one component, i.e.,  $k=1$, we 
make all cells of $C$ leaves below the node $C$ in~$T$ in decreasing value order
from left-to-right.  
Otherwise, we make $C_1,\ldots,C_k$ the children of $C$ from
left-to-right, and each $C_i$ is partitioned recursively.
In \cref{lem:sizeCi-optimal} we prove that each $C_i$ 
has size between $\alpha$ and $(1 + (m  + 1)(\alpha-1)\bigr)^2$,
and in \cref{thm:optimal-space} we prove that by setting 
\[
  \alpha=\max \left\{1, \floor{\frac{\sqrt{|C|/2}-1}{m+1}+1}\right\}
\]
we achieve an overall space usage of $O(N\lg m)$ bits.

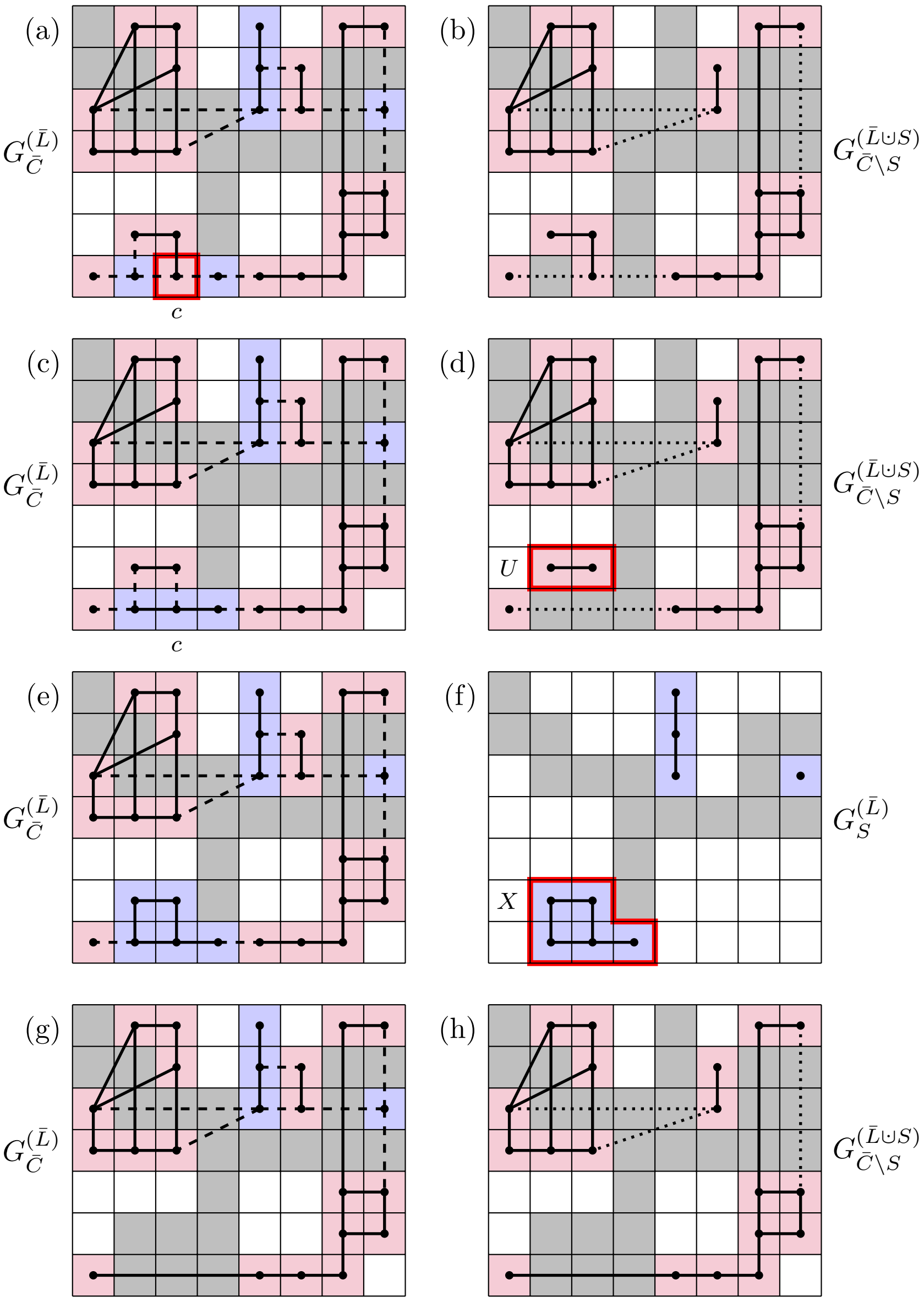
\begin{figure}
\centering
\begin{tikzpicture}[scale=0.5]
   \tikzset{Edge/.style={line width=1pt}}
  \begin{scope}[xshift=0cm]
    \foreach \i/\j in {2/1, 3/4, 0/0, 4/3, 3/7, 1/1, 5/3, 2/3, 1/7, 3/3, 2/6, 3/6, 2/2, 1/0, 1/6, 3/5}
      \fill[black!25] (\j,-\i) rectangle (\j+1,-\i-1);
    \foreach \i/\j in {3/1, 4/6, 5/1, 5/7, 0/2, 2/5, 6/2, 6/5, 3/0, 5/6, 0/1, 0/7, 1/2, 1/5, 6/4, 3/2, 4/7, 5/2, 2/0, 0/6, 6/0, 6/6}
      \fill[blue!20!red!20] (\j,-\i) rectangle (\j+1,-\i-1);
    \foreach \i/\j in {2/4, 0/4, 2/7, 6/1, 1/4, 6/3}
      \fill[blue!20] (\j,-\i) rectangle (\j+1,-\i-1);
    \node[anchor=north east] (0, 0) {\small (a)};
    \foreach \i/\j in {6/2}
      \draw[line width=2pt, color=red] (\j,-\i) rectangle (\j+1,-\i-1);
    \foreach \i/\j/\k/\l in {0/6/4/6, 3/0/3/1, 5/6/6/6, 0/1/3/1, 4/7/5/7, 6/5/6/6, 0/1/2/0, 1/5/2/5, 5/6/5/7, 0/4/1/4, 6/4/6/5, 1/4/2/4, 0/2/1/2, 4/6/4/7, 3/1/3/2, 5/2/6/2, 1/2/3/2, 0/1/0/2, 0/6/0/7, 1/2/2/0, 2/0/3/0, 5/1/5/2, 4/6/5/6}
      \draw[Edge] (\j+0.5,-\i-0.5) -- (\l+0.5,-\k-0.5);
    \foreach \i/\j/\k/\l in {}
      \draw[Edge, dotted] (\j+0.5,-\i-0.5) -- (\l+0.5,-\k-0.5);
    \foreach \i/\j/\k/\l in {2/4/3/2, 6/1/6/2, 2/4/2/0, 1/4/1/5, 6/3/6/2, 2/7/4/7, 6/1/6/0, 6/1/5/1, 2/4/2/5, 2/7/0/7, 6/3/6/4, 2/7/2/5}
      \draw[Edge, dashed] (\j+0.5,-\i-0.5) -- (\l+0.5,-\k-0.5);
    \foreach \i/\j in {0/1, 0/7, 2/4, 1/2, 0/4, 2/7, 1/5, 3/1, 6/1, 4/6, 6/4, 5/7, 5/1, 0/2, 3/2, 2/5, 4/7, 5/2, 6/2, 6/5, 2/0, 1/4, 3/0, 0/6, 5/6, 6/0, 6/6, 6/3}
      \fill (\j+0.5,-\i-0.5) circle (0.1);
    \draw(0,0) grid (8,-7);
    \node[anchor=north] at (2.5, -7) {\scriptsize $c$};
    \node[anchor=east] at (0, -3.5) {\small $\G{\bar{C}}{\bar{L}}$};
  \end{scope}
  \begin{scope}[xshift=10cm]
    \foreach \i/\j in {3/4, 4/3, 3/7, 2/2, 1/0, 1/6, 3/3, 3/6, 5/3, 2/4, 0/4, 2/1, 2/7, 6/1, 3/5, 0/0, 1/1, 1/4, 2/3, 1/7, 2/6, 6/3}
      \fill[black!25] (\j,-\i) rectangle (\j+1,-\i-1);
    \foreach \i/\j in {0/1, 0/7, 1/2, 1/5, 3/1, 4/6, 6/4, 5/7, 5/1, 0/2, 3/2, 2/5, 4/7, 5/2, 6/2, 6/5, 2/0, 3/0, 0/6, 5/6, 6/0, 6/6}
      \fill[blue!20!red!20] (\j,-\i) rectangle (\j+1,-\i-1);
    \node[anchor=north east] (0, 0) {\small (b)};
    \foreach \i/\j in {}
      \draw[line width=2pt, color=red] (\j,-\i) rectangle (\j+1,-\i-1);
    \foreach \i/\j/\k/\l in {0/1/3/1, 4/7/5/7, 6/5/6/6, 1/5/2/5, 0/1/2/0, 5/6/5/7, 0/1/0/2, 5/1/5/2, 4/6/5/6, 0/6/4/6, 3/0/3/1, 5/6/6/6, 6/4/6/5, 0/2/1/2, 4/6/4/7, 3/1/3/2, 5/2/6/2, 1/2/3/2, 0/6/0/7, 1/2/2/0, 2/0/3/0}
      \draw[Edge] (\j+0.5,-\i-0.5) -- (\l+0.5,-\k-0.5);
    \foreach \i/\j/\k/\l in {6/0/6/2, 6/2/6/4, 2/0/2/5, 0/7/4/7, 2/5/3/2}
      \draw[Edge, dotted] (\j+0.5,-\i-0.5) -- (\l+0.5,-\k-0.5);
    \foreach \i/\j/\k/\l in {}
      \draw[Edge, dashed] (\j+0.5,-\i-0.5) -- (\l+0.5,-\k-0.5);
    \foreach \i/\j in {0/1, 0/7, 1/2, 1/5, 3/1, 4/6, 6/4, 5/7, 5/1, 0/2, 3/2, 2/5, 4/7, 5/2, 6/2, 6/5, 2/0, 3/0, 0/6, 5/6, 6/0, 6/6}
      \fill (\j+0.5,-\i-0.5) circle (0.1);
    \draw(0,0) grid (8,-7);
    \node[anchor=west] at (8, -3.5) {\small $\G{\bar{C} \setminus S}{\bar{L} \Cup S}$};
  \end{scope}
  \begin{scope}[yshift=-8cm]
    \foreach \i/\j in {2/1, 3/4, 0/0, 4/3, 3/7, 1/1, 5/3, 2/3, 1/7, 3/3, 2/6, 3/6, 2/2, 1/0, 1/6, 3/5}
      \fill[black!25] (\j,-\i) rectangle (\j+1,-\i-1);
    \foreach \i/\j in {3/1, 4/6, 5/1, 5/7, 0/2, 2/5, 6/5, 3/0, 5/6, 0/1, 0/7, 1/2, 1/5, 6/4, 3/2, 4/7, 5/2, 2/0, 0/6, 6/0, 6/6}
      \fill[blue!20!red!20] (\j,-\i) rectangle (\j+1,-\i-1);
    \foreach \i/\j in {2/4, 6/2, 0/4, 2/7, 6/1, 1/4, 6/3}
      \fill[blue!20] (\j,-\i) rectangle (\j+1,-\i-1);
    \node[anchor=north east] (0, 0) {\small (c)};
    \foreach \i/\j in {}
      \draw[line width=2pt, color=red] (\j,-\i) rectangle (\j+1,-\i-1);
    \foreach \i/\j/\k/\l in {0/6/4/6, 3/0/3/1, 5/6/6/6, 0/1/3/1, 4/7/5/7, 6/2/6/3, 6/5/6/6, 0/1/2/0, 1/5/2/5, 5/6/5/7, 0/4/1/4, 6/1/6/2, 6/4/6/5, 1/4/2/4, 0/2/1/2, 4/6/4/7, 3/1/3/2, 1/2/3/2, 0/1/0/2, 0/6/0/7, 1/2/2/0, 2/0/3/0, 5/1/5/2, 4/6/5/6}
      \draw[Edge] (\j+0.5,-\i-0.5) -- (\l+0.5,-\k-0.5);
    \foreach \i/\j/\k/\l in {}
      \draw[Edge, dotted] (\j+0.5,-\i-0.5) -- (\l+0.5,-\k-0.5);
    \foreach \i/\j/\k/\l in {2/4/3/2, 2/4/2/0, 1/4/1/5, 6/2/5/2, 2/7/4/7, 6/1/6/0, 6/1/5/1, 2/4/2/5, 2/7/0/7, 6/3/6/4, 2/7/2/5}
      \draw[Edge, dashed] (\j+0.5,-\i-0.5) -- (\l+0.5,-\k-0.5);
    \foreach \i/\j in {0/1, 0/7, 2/4, 1/2, 0/4, 2/7, 1/5, 3/1, 6/1, 4/6, 6/4, 5/7, 5/1, 0/2, 3/2, 2/5, 4/7, 5/2, 6/2, 6/5, 2/0, 1/4, 3/0, 0/6, 5/6, 6/0, 6/6, 6/3}
      \fill (\j+0.5,-\i-0.5) circle (0.1);
    \draw(0,0) grid (8,-7);
    \node[anchor=north] at (2.5, -7) {\scriptsize $c$};
    \node[anchor=east] at (0, -3.5) {\small $\G{\bar{C}}{\bar{L}}$};
  \end{scope}
  \begin{scope}[xshift=10cm, yshift=-8cm]
    \foreach \i/\j in {3/4, 4/3, 3/7, 2/2, 1/0, 1/6, 6/2, 3/3, 3/6, 5/3, 2/4, 0/4, 2/1, 2/7, 6/1, 3/5, 0/0, 1/1, 1/4, 2/3, 1/7, 2/6, 6/3}
      \fill[black!25] (\j,-\i) rectangle (\j+1,-\i-1);
    \foreach \i/\j in {0/1, 0/7, 1/2, 1/5, 3/1, 4/6, 6/4, 5/7, 5/1, 0/2, 3/2, 2/5, 4/7, 5/2, 6/5, 2/0, 3/0, 0/6, 5/6, 6/0, 6/6}
      \fill[blue!20!red!20] (\j,-\i) rectangle (\j+1,-\i-1);
    \node[anchor=north east] (0, 0) {\small (d)};
    \draw[line width=2pt, color=red] (1,-5) rectangle ++(2,-1);
    \foreach \i/\j/\k/\l in {0/1/3/1, 4/7/5/7, 6/5/6/6, 1/5/2/5, 0/1/2/0, 5/6/5/7, 0/1/0/2, 5/1/5/2, 4/6/5/6, 0/6/4/6, 3/0/3/1, 5/6/6/6, 6/4/6/5, 0/2/1/2, 4/6/4/7, 3/1/3/2, 1/2/3/2, 0/6/0/7, 1/2/2/0, 2/0/3/0}
      \draw[Edge] (\j+0.5,-\i-0.5) -- (\l+0.5,-\k-0.5);
    \foreach \i/\j/\k/\l in {6/0/6/4, 2/0/2/5, 2/5/3/2, 0/7/4/7}
      \draw[Edge, dotted] (\j+0.5,-\i-0.5) -- (\l+0.5,-\k-0.5);
    \foreach \i/\j/\k/\l in {}
      \draw[Edge, dashed] (\j+0.5,-\i-0.5) -- (\l+0.5,-\k-0.5);
    \foreach \i/\j in {0/1, 0/7, 1/2, 1/5, 3/1, 4/6, 6/4, 5/7, 5/1, 0/2, 3/2, 2/5, 4/7, 5/2, 6/5, 2/0, 3/0, 0/6, 5/6, 6/0, 6/6}
      \fill (\j+0.5,-\i-0.5) circle (0.1);
    \draw(0,0) grid (8,-7);
    \node[anchor=east] at (1, -5.5) {\scriptsize $U$};
    \node[anchor=west] at (8, -3.5) {\small $\G{\bar{C} \setminus S}{\bar{L} \Cup S}$};
  \end{scope}
  \begin{scope}[yshift=-16cm]
    \foreach \i/\j in {2/1, 3/4, 0/0, 4/3, 3/7, 1/1, 5/3, 2/3, 1/7, 3/3, 2/6, 3/6, 2/2, 1/0, 1/6, 3/5}
      \fill[black!25] (\j,-\i) rectangle (\j+1,-\i-1);
    \foreach \i/\j in {3/1, 4/6, 5/7, 0/2, 2/5, 6/5, 3/0, 5/6, 0/1, 0/7, 1/2, 1/5, 6/4, 3/2, 4/7, 2/0, 0/6, 6/0, 6/6}
      \fill[blue!20!red!20] (\j,-\i) rectangle (\j+1,-\i-1);
    \foreach \i/\j in {2/4, 6/2, 0/4, 2/7, 6/1, 5/1, 1/4, 6/3, 5/2}
      \fill[blue!20] (\j,-\i) rectangle (\j+1,-\i-1);
    \node[anchor=north east] (0, 0) {\small (e)};
    \foreach \i/\j in {}
      \draw[Edge, color=red] (\j,-\i) rectangle (\j+1,-\i-1);
    \foreach \i/\j/\k/\l in {0/6/4/6, 3/0/3/1, 5/6/6/6, 0/1/3/1, 4/7/5/7, 6/2/6/3, 6/5/6/6, 0/1/2/0, 1/5/2/5, 5/6/5/7, 0/4/1/4, 6/1/6/2, 6/4/6/5, 5/1/6/1, 1/4/2/4, 0/2/1/2, 4/6/4/7, 3/1/3/2, 5/2/6/2, 1/2/3/2, 0/1/0/2, 0/6/0/7, 1/2/2/0, 2/0/3/0, 5/1/5/2, 4/6/5/6}
      \draw[Edge] (\j+0.5,-\i-0.5) -- (\l+0.5,-\k-0.5);
    \foreach \i/\j/\k/\l in {}
      \draw[Edge, dotted] (\j+0.5,-\i-0.5) -- (\l+0.5,-\k-0.5);
    \foreach \i/\j/\k/\l in {2/4/3/2, 2/4/2/0, 1/4/1/5, 2/7/4/7, 6/1/6/0, 2/4/2/5, 2/7/0/7, 6/3/6/4, 2/7/2/5}
      \draw[Edge, dashed] (\j+0.5,-\i-0.5) -- (\l+0.5,-\k-0.5);
    \foreach \i/\j in {0/1, 0/7, 2/4, 1/2, 0/4, 2/7, 1/5, 3/1, 6/1, 4/6, 6/4, 5/7, 5/1, 0/2, 3/2, 2/5, 4/7, 5/2, 6/2, 6/5, 2/0, 1/4, 3/0, 0/6, 5/6, 6/0, 6/6, 6/3}
      \fill (\j+0.5,-\i-0.5) circle (0.1);
    \draw(0,0) grid (8,-7);
    \node[anchor=east] at (0, -3.5) {\small $\G{\bar{C}}{\bar{L}}$};
  \end{scope}
  \begin{scope}[xshift=10cm, yshift=-16cm]
    \foreach \i/\j in {2/1, 3/4, 0/0, 4/3, 3/7, 1/1, 5/3, 2/3, 1/7, 3/3, 2/6, 3/6, 2/2, 1/0, 1/6, 3/5}
      \fill[black!25] (\j,-\i) rectangle (\j+1,-\i-1);
    \foreach \i/\j in {2/4, 6/2, 0/4, 2/7, 6/1, 5/1, 1/4, 6/3, 5/2}
      \fill[blue!20] (\j,-\i) rectangle (\j+1,-\i-1);
    \node[anchor=north east] (0, 0) {\small (f)};
    \foreach \i/\j in {}
      \draw[Edge, color=red] (\j,-\i) rectangle (\j+1,-\i-1);
    \foreach \i/\j/\k/\l in {6/1/6/2, 5/1/6/1, 1/4/2/4, 5/1/5/2, 5/2/6/2, 6/2/6/3, 0/4/1/4}
      \draw[Edge] (\j+0.5,-\i-0.5) -- (\l+0.5,-\k-0.5);
    \foreach \i/\j/\k/\l in {}
      \draw[Edge, dotted] (\j+0.5,-\i-0.5) -- (\l+0.5,-\k-0.5);
    \foreach \i/\j/\k/\l in {}
      \draw[Edge, dashed] (\j+0.5,-\i-0.5) -- (\l+0.5,-\k-0.5);
    \foreach \i/\j in {2/4, 6/2, 0/4, 2/7, 6/1, 5/1, 1/4, 6/3, 5/2}
      \fill (\j+0.5,-\i-0.5) circle (0.1);
    \draw[line width=2pt, color=red] (1,-5)--(1,-7)--(4,-7)--(4,-6)--(3,-6)--(3,-5)--cycle;
    \draw(0,0) grid (8,-7);
    \node[anchor=east] at (1, -5.5) {\scriptsize $X$};
    \node[anchor=west] at (8, -3.5) {\small $\G{S}{\bar{L}}$};
  \end{scope}
  \begin{scope}[yshift=-24cm]
    \foreach \i/\j in {3/4, 4/3, 3/7, 5/1, 2/2, 1/0, 1/6, 6/2, 3/3, 3/6, 5/3, 2/1, 6/1, 3/5, 5/2, 0/0, 1/1, 2/3, 1/7, 2/6, 6/3}
      \fill[black!25] (\j,-\i) rectangle (\j+1,-\i-1);
    \foreach \i/\j in {3/1, 4/6, 5/7, 0/2, 2/5, 6/5, 3/0, 5/6, 0/1, 0/7, 1/2, 1/5, 6/4, 3/2, 4/7, 2/0, 0/6, 6/0, 6/6}
      \fill[blue!20!red!20] (\j,-\i) rectangle (\j+1,-\i-1);
    \foreach \i/\j in {2/4, 0/4, 2/7, 1/4}
      \fill[blue!20] (\j,-\i) rectangle (\j+1,-\i-1);
    \node[anchor=north east] (0, 0) {\small (g)};
    \foreach \i/\j in {}
      \draw[Edge, color=red] (\j,-\i) rectangle (\j+1,-\i-1);
    \foreach \i/\j/\k/\l in {0/6/4/6, 3/0/3/1, 5/6/6/6, 0/1/3/1, 4/7/5/7, 6/5/6/6, 0/1/2/0, 1/5/2/5, 5/6/5/7, 0/4/1/4, 6/4/6/5, 6/0/6/4, 1/4/2/4, 0/2/1/2, 4/6/4/7, 3/1/3/2, 1/2/3/2, 0/1/0/2, 0/6/0/7, 1/2/2/0, 2/0/3/0, 4/6/5/6}
      \draw[Edge] (\j+0.5,-\i-0.5) -- (\l+0.5,-\k-0.5);
    \foreach \i/\j/\k/\l in {}
      \draw[Edge, dotted] (\j+0.5,-\i-0.5) -- (\l+0.5,-\k-0.5);
    \foreach \i/\j/\k/\l in {2/4/3/2, 2/4/2/0, 1/4/1/5, 2/7/4/7, 2/4/2/5, 2/7/0/7, 2/7/2/5}
      \draw[Edge, dashed] (\j+0.5,-\i-0.5) -- (\l+0.5,-\k-0.5);
    \foreach \i/\j in {0/1, 0/7, 2/4, 1/2, 0/4, 2/7, 1/5, 3/1, 4/6, 6/4, 5/7, 0/2, 3/2, 2/5, 4/7, 6/5, 2/0, 1/4, 3/0, 0/6, 5/6, 6/0, 6/6}
      \fill (\j+0.5,-\i-0.5) circle (0.1);
    \draw(0,0) grid (8,-7);
    \node[anchor=east] at (0, -3.5) {\small $\G{\bar{C}}{\bar{L}}$};
  \end{scope}
  \begin{scope}[xshift=10cm, yshift=-24cm]
    \foreach \i/\j in {3/4, 4/3, 3/7, 5/1, 2/2, 1/0, 1/6, 6/2, 3/3, 3/6, 5/3, 2/4, 0/4, 2/1, 2/7, 6/1, 3/5, 5/2, 0/0, 1/1, 1/4, 2/3, 1/7, 2/6, 6/3}
      \fill[black!25] (\j,-\i) rectangle (\j+1,-\i-1);
    \foreach \i/\j in {0/1, 0/7, 1/2, 1/5, 3/1, 4/6, 6/4, 5/7, 0/2, 3/2, 2/5, 4/7, 6/5, 2/0, 3/0, 0/6, 5/6, 6/0, 6/6}
      \fill[blue!20!red!20] (\j,-\i) rectangle (\j+1,-\i-1);
    \node[anchor=north east] (0, 0) {\small (h)};
    \foreach \i/\j in {}
      \draw[Edge, color=red] (\j,-\i) rectangle (\j+1,-\i-1);
    \foreach \i/\j/\k/\l in {0/1/3/1, 4/7/5/7, 6/5/6/6, 1/5/2/5, 0/1/2/0, 5/6/5/7, 0/1/0/2, 4/6/5/6, 0/6/4/6, 3/0/3/1, 5/6/6/6, 6/4/6/5, 6/0/6/4, 0/2/1/2, 4/6/4/7, 3/1/3/2, 1/2/3/2, 0/6/0/7, 1/2/2/0, 2/0/3/0}
      \draw[Edge] (\j+0.5,-\i-0.5) -- (\l+0.5,-\k-0.5);
    \foreach \i/\j/\k/\l in {2/0/2/5, 2/5/3/2, 0/7/4/7}
      \draw[Edge, dotted] (\j+0.5,-\i-0.5) -- (\l+0.5,-\k-0.5);
    \foreach \i/\j/\k/\l in {}
      \draw[Edge, dashed] (\j+0.5,-\i-0.5) -- (\l+0.5,-\k-0.5);
    \foreach \i/\j in {0/1, 0/7, 1/2, 1/5, 3/1, 4/6, 6/4, 5/7, 0/2, 3/2, 2/5, 4/7, 6/5, 2/0, 3/0, 0/6, 5/6, 6/0, 6/6}
      \fill (\j+0.5,-\i-0.5) circle (0.1);
    \draw(0,0) grid (8,-7);
    \node[anchor=west] at (8, -3.5) {\small $\G{\bar{C} \setminus S}{\bar{L} \Cup S}$};
  \end{scope}
\end{tikzpicture}
\caption{Illustration of one iteration of the \textbf{for}-loop 
  in the procedure Partition$(L, C, \alpha)$ with $\alpha=4$.
  Cell colors: grey $\bar{L}$, blue $S$, red $\bar{C}\setminus S$, 
  and white $R=M\setminus (\bar{L} \Cup \bar{C})$. 
  Edge types: solid internal in $S$ or $\bar{C} \setminus S$, 
  dashed between $S$ and $\bar{C} \setminus S$, and
  dotted = new internal in $\bar{C} \setminus S$.
  (a) $\G{\bar{C}}{\bar{L}}$ and 
  (b) $\G{\bar{C} \setminus S}{\bar{L} \Cup S}$.
  After adding $c$ to $S$ in Line~7:
  (c) $\G{\bar{C}}{\bar{L}}$ and 
  (d) $\G{\bar{C} \setminus S}{\bar{L} \Cup S}$.
  After adding component $U$ from $\G{\bar{C} \setminus S}{\bar{L} \Cup S}$ to $S$ in Line~9:
  (e) $\G{\bar{C}}{\bar{L}}$ and
  (f) $\G{S}{\bar{L}}$.
  After making $X$ the next component $C_{i+1}$ and including $X$ in $\bar{L}$ in Lines~12--16:
  (g) $\G{\bar{C}}{\bar{L}}$ and 
  (h) $\G{\bar{C} \setminus S}{\bar{L} \Cup S}$.}

\label{fig:partition-adjacency}
\end{figure}

The procedure Partition$(L, C, \alpha)$ in addition to $C$ and $\alpha$ 
also takes as argument the set of cells $L$ 
at the leaves in the final tree~$T$
\emph{to the left of} $C$, i.e., given $C$ and $L$, 
we for the recursive partitioning of $C_i$ 
use the corresponding $L_i=L\Cup C_1\Cups C_{i-1}$. 
To apply Partition$(L,C,\alpha)$, the graph $\G{C}{L}$ must be connected, 
in the following denoted that $C$ is $L$-\emph{connected}.
The components $C_1,\ldots,C_k$ are identified from left-to-right, where
$C_{i+1}$ is the next component under construction.
An invariant of the \textbf{for}-loop in  Line~5 in
procedure Partition is that
$\bar{L}=L \Cup C_1 \Cups  C_i$ and
$\bar{C} = C \setminus  (C_1\Cups C_i)$.
This follows trivially by the initialization in Lines~1--3 and the updates in Lines~12--16.
The set $S \subseteq \bar{C}$ contains the candidate cells to be included in $C_{i+1}$, 
where $S$ is initially empty (Line~4) and the cells from $C$ are added to $S$ in decreasing value order (Lines~5--7).
As soon as there is a large $\bar{L}$-connected component~$X \subseteq S$ of size $|X| \geq \alpha$ in $S$ (Lines~10--11) we make $X$
the next component~$C_{i+1}$ and remove the cells in $C_{i+1}$ from both $\bar{C}$ and $S$ and add them to $\bar{L}$ (Lines~13--16), 
since $C_{i+1}$ will be to the left of the remaining cells in~$\bar{C}$, which eventually will form $C_{i+2},\ldots,C_k$.
To prevent ever creating components of size $<\alpha$, 
we in Lines~8--9 always include small components from \smash{$\G{\bar{C}\setminus S}{\bar{L} \Cup S}$} in $S$
(i.e., a cell~$c$ can be added to $S$ in Line~9 before it will be considered in Line~5, but then it is skipped in Line~6).
\Cref{fig:partition-adjacency} illustrates one iteration of the \textbf{for}-loop of Partition.

In the following we argue about the properties of the resulting tree~$T$.
By Lines~10--16 the constructed $C_i$ components are $L_i$-connected and have size at least $\alpha$.
To ensure that $S$ is empty at the end of the execution of Partition, where $S=\bar{C}$,
the \textbf{for}-loop in Line~5 maintains the following invariants: 
\begin{enumerate}
  \itemsep0pt
  \item[\textit{i})]
     All connected components in $\G{\bar{C}}{\bar{L}}$ have size $\geq \alpha$.
  \item[\textit{ii})]
     All connected components in $\G{\bar{C} \setminus S}{\bar{L} \Cup S}$ have size $\geq \alpha$.
  \item[\textit{iii})]
     All connected components in $\G{S}{\bar{L}}$ have size $< \alpha$.
\end{enumerate}
Invariant \textit{i}) ensures that the remaining cells in $\bar{C}$ can still be partitioned into components of size at least $\alpha$,
invariant \textit{ii}) ensures that invariant~\textit{i}) would also be satsfied if we make everything currently in~$S$ the next $C_{i+1}$, and 
invariant \textit{iii}) ensures that all potential connected components of size $\geq \alpha$ in~$S$ have been made into $C_i$ components.
When all cells in~$C$ have been considered in Line~5, 
they have all been added to~$S$ in Lines~7 or~9 and exactly those in $C_i$ have been removed again from~$S$ in Line~15,
i.e., when the \textbf{for}-loop terminates, $S=\bar{C}$ and invariants \textit{i}) and \textit{iii}) imply $S=\emptyset$.

\begin{figure}[t]
  \centering
  \begin{minipage}{0pt}
    \newcommand{\N}[1]{{\small #1}}
    \newcommand{\Comment}[1]{\quad\quad\quad$\triangleright$~\textit{#1}}
    \begin{tabbing}
      xxxx\=xxx\=xxx\=xxx\=xxx\=\kill
      \textbf{procedure} Partition$(L,C,\alpha)$ \\
      \N{1} \> $i=0$          \>\> \Comment{Number of subcomponents $C_1,\ldots,C_i$ of $C$ constructed so far} \\
      \N{2} \> $\bar{L} = L$  \>\> \Comment{$\bar{L} = L \Cup C_1 \Cups C_i$} \\
      \N{3} \> $\bar{C}=C$    \>\> \Comment{$\bar{C}= C \setminus (C_1 \Cups C_i)$} \\
      \N{4} \> $S=\emptyset$  \>\> \Comment{$S \subseteq \bar{C}$} \\
      \N{5} \> \textbf{for} cell $c$ in $C$ in decreasing value order \textbf{do} \\
      \N{6} \>\> \textbf{if} $c \in \bar{C} \setminus S$ \textbf{then} \Comment{$c$ is not already included in $S \Cup C_1\Cups C_i$} \\
      \N{7} \>\>\> $S = S \Cup \{c\}$ \\
      \N{8} \>\>\> \textbf{for} $U$ a connected component of $\bar{C}\setminus S$ in \smash{$\G{\bar{C}\setminus S}{\bar{L} \Cup S}$} \textbf{do} \\
      \N{9} \>\>\>\> \textbf{if} $|U|<\alpha$ \textbf{then} $S=S \Cup U$ \\
      \N{10} \>\>\> $X$ = largest connected component of $S$ in \smash{$\G{S}{\bar{L}}$} \\
      \N{11} \>\>\> \textbf{if} $|X|\ge\alpha$ \textbf{then} \\
      \N{12} \>\>\>\> $C_{i+1} = X$ \\
      \N{13} \>\>\>\> $\bar{L} = \bar{L}\Cup C_{i+1}$ \\
      \N{14} \>\>\>\> $\bar{C} = \bar{C} \setminus C_{i+1}$ \\
      \N{15} \>\>\>\> $S = S \setminus C_{i+1}$ \\
      \N{16} \>\>\>\> $i=i+1$ \\
      \N{17} \> \textbf{return} $C_1,\ldots,C_i$
    \end{tabbing}
  \end{minipage}
  \caption{The procedure Partition for constructing a disjoint partition
    $C_1,\ldots,C_k$ of a component $C$ used in the $O(N\lg m)$ bits encoding.
    Input requirements are that $L$ and $C$ are disjoint set of cells, 
    $\G{C}{L}$ is a connected graph, and $1 \leq \alpha \leq |C|$.
    The set $L$ are the cells which eventually will be to the left of the component $C$
    in the final hierarchical decomposition tree~$T$.}
  \label{fig:partition}
\end{figure}

Invariants~\textit{i}--\textit{iii}) are trivially satisfied after Line~4 by the input requirements $|C| \geq \alpha$ and $C$ being $L$-connected.
We now argue that the updates in Lines~6--16 maintain the invariants.
Invariant~\textit{i}) is not affected as long as Lines~12--16 are not executed.
Whenever a cell~$c$ from $\bar{C}$ is added to $S$ (Line~7), this can disconnect cells 
in $\G{\bar{C}\setminus (S \Cup \{c\})}{\bar{L}\Cup S \Cup \{c\}}$
that were connected in 
$\G{\bar{C} \setminus S}{\bar{L \Cup S}}$ (via edges adjacent to $c$ in $\G{\bar{C}\setminus S}{\bar{L}\Cup S}$). 
After having included $c$ in $S$, 
all small $(\bar{L}\Cup S)$-connected components in $\bar{C}\setminus S$  with size $< \alpha$  are also added to $S$ in Lines~8--9,
i.e., invariants \textit{i}) and \textit{ii}) are satisfied before the updates in Lines~12--16.
These updates leave $\G{\bar{C}}{\bar{L}}$ unchanged, whereas all connected components in $\G{\bar{C}\setminus S}{\bar{L}\Cup S}$ by construction have size $\geq \alpha$ after Lines~7--9.
Note that Line~9 moves cells to $S$ not yet considered by the \textbf{for}-loop in Line~5, i.e., 
these cells should be skipped (in Line~6) when they are eventually considered by Line~5.

Adding cells to $S$ in Lines~7--9 may create $\bar{L}$-connected components with size $\geq \alpha$ in $S$.
Since we only add to $S$ the cell $c$ and connected components adjacent to $c$ in $\G{\bar{C} \setminus S}{\bar{L}\Cup S}$,
these added cells are all $\bar{L}$-connected in the resulting set $S$, 
i.e., if an $\bar{L}$-connected component in $S$ now has size $\geq \alpha$ then it contains all the cells added in Lines~7--9, 
and therefore at most one component can get size $\geq \alpha$ in $\G{S}{\bar{L}}$.
By removing such a component from $S$ in Lines~11--16, invariant \textit{iii}) is maintained after Lines~6--16.
Removing the same nodes from both $\bar{C}$ and $S$, and adding them in $\bar{L}$, leaves $\bar{L}\Cup S$ and $\bar{C} \setminus S$ unchanged, i.e., invariant~\textit{ii}) remains satisfied independent of the updates in Lines~12-16.

Finally, we need to argue that invariant~\textit{i}) is maintained if Lines~12--16 are executed. 
By invariant~\textit{ii}) all connected components in $\G{\bar{C} \setminus S}{\bar{L} \Cup S}$ have size $\geq \alpha$,
i.e., cells in $\bar{C} \setminus S$ are also in connected components of size at least $\alpha$ in \smash{$\G{\bar{C}}{\bar{L}}$}.
We only need to argue that this also applies to cells in $S$ after the updates in Lines~12--16.
We observe that when $X \subseteq S$ is promoted to $C_{i+1}$, 
then $X$ is a maximal connected component in $S$, i.e., 
no other cell in $S$ is $\bar{L}$-adjacent to a cell in $X$.
Since the other cells in $S$ by invariant~\textit{i}) were part of an $\bar{L}$-connected component in $\bar{C}$, 
they must be $\bar{L}$-adjacent to cells in $\bar{C}$, 
and these cells must still be in $\bar{C}$, otherwise they would also be part of $X$. 
But by invariant~\textit{ii}) all connected components in $\G{\bar{C} \setminus S}{\bar{L} \Cup S}$ have size $\geq \alpha$, 
i.e., all remaining cells in $S$ are also in connected components of size at least $\alpha$ in the resulting
\smash{$\G{\bar{C}}{\bar{L}}$}. This completes the proof for invariants~\textit{i}--\textit{iii}).

We next consider the size of the constructed components. 
The parameter $\alpha$ immediately ensures a lower bound of~$\alpha$ on the constructed components by Line~11. 
We next prove an upper bound on the component sizes. 

\begin{lemma}
  \label{lem:sizeCi-optimal}
  Procedure Partition creates a disjoint partition $C_1 \Cups C_k$ of $C$, where
  each $C_i$ is $L_i$-connected and has size $\alpha\le |C_i|\leq \bigl(1 + (m  + 1)(\alpha-1)\bigr)^2$.
\end{lemma}

\begin{proof}
  By the definition of $X$ in Line~10 we know that each $C_{i+1}$ is $L_{i+1}$-connected.
  By invariants \textit{i}) and \textit{iii}) we know that $S=\bar{C}$ is empty when all cells have been considered added to $S$ by the \textbf{for}-loop in Lines~5--6, i.e., all cells have been made into $C_i$ components of size at least $\alpha$ in Lines 12--16.
  To upper bound the size of the components,
  consider the cell $c \in C_{i+1}$ triggering the creation of the component $C_{i+1}=X$ in Lines~12--16. The cell $c \in \bar{C} \setminus S$ is at most $(\bar{L} \cup S)$-adjacent to $2m$ other cells in $\bar{C}\setminus S$ (\cref{lem:degreeL}). 
  Similarly as in the proof of \cref{lem:sizeCi}, these 
  at most $2m$ cells can be in at most $m+1$ different components in $\G{\bar{C} \setminus (S \Cup \{c\})}{\bar{L} \Cup S}$. 
  It follows that Line~9 at most $m+1$ times adds at most $\alpha - 1$ cells to $S$, in addition to the cell $c$ already added in Line~7. 
  In total at most $1 + (m + 1)(\alpha - 1)$ cells are added to $S$ in Lines~7--9. 
  The set $X$ contains these cells and additionally all $\bar{L}$-connected cells already in $S$, which are $\bar{L}$-adjacent to these added cells. 
  Since each cell from $\bar{C}\setminus S$ similarly is $\bar{L}$-adjacent to at most $m+1$ 
  existing $\bar{L}$-connected components in $S$, 
  each component of size at most $\alpha-1$ by invariant~\textit{iii}), i.e., 
  at most $(m + 1)(\alpha -1)$ existing cells in $S$ are added to $X$ for each cell added from $\bar{C}\setminus S$. It follows that 
  $
  |X| \leq \bigl(1 + (m + 1)(\alpha - 1)\bigr)\bigl(1 + (m + 1)(\alpha -1)\bigr)
  = \bigl(1 + (m + 1)(\alpha -1)\bigr)^2
  $.
\end{proof}

\Cref{lem:sizeCi-optimal} implies the following bound on the number of child components.

\begin{corollary}
  \label{cor:subcomponent-size}
  By setting \smash{$\alpha=\max \Bigl\{1, \Bigl\lfloor{\frac{\sqrt{|C|/2}-1}{m+1}+1}\Bigr\rfloor\Bigr\}$}, 
  we either have $\alpha=1$ and $|C_i|=1$, or $\alpha > 1$ and $|C_i| \leq |C|/2$.
\end{corollary}

\begin{proof}
  For $\alpha>1$, \cref{lem:sizeCi-optimal} implies
  $|C_i|
  \leq \bigl(1 + (m  + 1)(\alpha-1)\bigr)^2
  = \Bigl(1 + (m  + 1)\Bigl(\Bigl\lfloor{\frac{\sqrt{|C|/2}-1}{m+1}+1}\Bigr\rfloor-1\Bigr)\Bigr)^2
  \leq \Bigl(1 + (m  + 1)\frac{\sqrt{|C|/2}-1}{m+1}\Bigr)^2
  = |C|/ 2$.
\end{proof}

The following lemma implies that \cref{req:query} is satisfied, and the resulting hierarchical decomposition tree can be used to correctly answer 2D-RMQ queries.

\begin{lemma}
  For disjoint input sets $C$ and $L$ to Partition, let $R=M\setminus (L\Cup C)$. 
  Assume any query $q$ satisfying $q\cap C\neq\emptyset$ and $q\cap R\neq\emptyset$
  implies the answer to $q$ is in $R$,
  then the same property also
  holds for each~$C_1,\ldots,C_k$: For $R_i=R\Cup C_{i+1}\Cups C_k$,
  if a query $q$ satisfies $q\cap C_i\neq\emptyset$ and $q\cap
  R_i\neq\emptyset$, then the answer to $q$ is in $R_i$.
\end{lemma}

\begin{proof}
  Consider a query $q$ with non-empty overlap with both $C_i$ and $R_i$.  If
  $q \cap R$ is nonempty,
  then by the assumption of the lemma the answer
  to the query $q$ is in $R\subseteq R_i$.
  Otherwise $q\subseteq L\Cup C$.  
  This implies $q \cap C$ is one big $L$-connected set of cells, 
  and also $q \cap (C \setminus X)$ is $(L \cup X)$-connected for any subset $X \subseteq C$.
  In particular when constructing $C_{i+1}$ we have $q \cap \bar{C}$ is $\bar{L}$-connected,
  where $\bar{C} = C \setminus (C_1 \Cups C_i)$. 
  If Line~9 at some point moves any cell from $q \cap (\bar{C} \setminus S)$ to $S$, 
  then all cells in $q \cap (\bar{C} \setminus S)$ are $(\bar{L} \cup S)$-connected  and are moved to $S$ in Line~9 as part of a single $U$. 
  It follows that if $q \cap C_{i+1}$ is nonempty, then $C_{i+1} \supseteq q \cap \bar{C}$,   
  and $q \cap R_{i+1}$ is empty.
  It follows that, if $q \cap R_{i+1}$ is nonempty, 
  then Line~9 has never moved cells from $q \cap \bar{C}$ to $S$, i.e.,
  elements are only moved from $q \cap (\bar{C} \setminus S)$ to $S$ in Line~7, 
  and we have the invariant that all cell values in $q \cap S$ are larger than those in $q \cap (\bar{C} \setminus S)$, 
  since Line~5 considers cells in decreasing value order. 
  It follows that all cells in $q \cap R_{i+1}$ store values larger than cells in~$C_{i+1}$,
  and the answer to the 2D-RMQ query~$q$ is in $R_{i+1}$.
\end{proof}

\begin{figure}
  \centering

  \begin{tikzpicture}
    % Matrix M
    \begin{scope}[thick, yscale=0.5, xscale=0.6]
      \node[below] at (3.0,-3) {Input matrix $M$};
      \draw[line cap=rect] (0,0) grid (6,-3);
      \foreach \j in {0,...,5} \node[anchor=south] at (\j+0.5,0) {\scriptsize $\j$};
      \foreach \i in {0,...,2} \node[anchor=east] at (0,-\i-0.5) {\scriptsize $\i$};
          \foreach \row [count=\i from 0] in {
        {12, 4, 9, 18, 11, 14},
        {16, 8, 3, 10, 6, 1},
        {17, 5, 7, 15, 2, 13}}
        \foreach \value [count=\j from 0] in \row
          \node at (\j+0.5,-\i-0.5) {\small \value};
      % Matrix M'
      \begin{scope}[yshift=-5cm]
        \node[below] at (3.0,-3) {Decoded matrix $M'$};
        \draw[line cap=rect] (0,0) grid ++(6,-3);
        \foreach \i/\j [count=\k from 1] in {1/5,2/4,2/5,1/2,1/4,0/1,2/1,2/2,0/2,1/1,0/0,1/0,2/0,0/4,0/5,1/3,2/3,0/3}
          \node at (\j+0.5,-\i-0.5) {\small \k};
      \end{scope}
    \end{scope}
    % Tree T
    \begin{scope}[thick, xshift=4.5cm, yshift=0.1cm, yscale=0.8, xscale=0.645]
      \node (T) at (8,-5.7) {Hierarchical decomposition tree $T$ of input matrix $M$};
      \foreach \l/\x/\y/\t in { A/7.4375/0/{A}, B/2.25/-1/{B}, C/1.0/-2/{C}, D/3.5/-2/{D}, E/6.5/-1/{E}, F/12.625/-1/{F}, G/10.5/-2/{G}, H/14.75/-2/{H}, I/13.5/-3/{I}, J/16.0/-3/{J} }
        \node[draw, circle, inner sep=2.5pt, outer sep=0pt,label=above:{\t}] (\l) at (\x,\y) {};
      \foreach \l/\x/\y/\t in { L0/0/-3/{\scriptsize(0,3)}\\18, L1/1/-3/{\scriptsize(2,3)}\\15, L2/2/-3/{\scriptsize(1,3)}\\10, L3/3/-3/{\scriptsize(0,5)}\\14, L4/4/-3/{\scriptsize(0,4)}\\11, L5/5/-2/{\scriptsize(2,0)}\\17, L6/6/-2/{\scriptsize(1,0)}\\16, L7/7/-2/{\scriptsize(0,0)}\\12, L8/8/-2/{\scriptsize(1,1)}\\8, L9/9/-3/{\scriptsize(0,2)}\\9, L10/10/-3/{\scriptsize(2,2)}\\7, L11/11/-3/{\scriptsize(2,1)}\\5, L12/12/-3/{\scriptsize(0,1)}\\4, L13/13/-4/{\scriptsize(1,4)}\\6, L14/14/-4/{\scriptsize(1,2)}\\3, L15/15/-4/{\scriptsize(2,5)}\\13, L16/16/-4/{\scriptsize(2,4)}\\2, L17/17/-4/{\scriptsize(1,5)}\\1 }
        \node[draw, rectangle, outer sep=0pt,label=below:{\parbox{5em}{\centering\small \t}}] (\l) at (\x,\y) {};
      \foreach \u/\v in {A/B,A/F,B/D,C/L0,C/L2,D/L3,E/L5,E/L6,E/L8,F/H,G/L9,G/L10,G/L12,H/J,I/L13,J/L15,J/L17} \draw (\u)--(\v);
      \foreach \u/\v in {A/E,B/C,C/L1,D/L4,E/L7,F/G,G/L11,H/I,I/L14,J/L16}
    \draw[ultra thick, -latex] (\u)--(\v);
    \end{scope}
    % DFS(T)
    \begin{scope}[thick, yshift=-5.5cm, yscale=0.8, xscale=0.65]
      \node[right] at (0,0) {DFS($T$)};
      \foreach \l/\x/\y/\t in { A/3.46875/0/A, E/1.5/-1/E, L7/1/-2/{\scriptsize(0,0)}, L6/1/-3/{\scriptsize(1,0)}, L5/1/-4/{\scriptsize(2,0)}, L8/2/-2/{\scriptsize(1,1)}, F/5.4375/-1/F, G/4.125/-2/G, L11/3.25/-3/{\scriptsize(2,1)}, L10/3.25/-4/{\scriptsize(2,2)}, B/3.25/-5/B, C/2.5/-6/C, L1/2/-7/{\scriptsize(2,3)}, L2/3.0/-7/{\scriptsize(1,3)}, L0/3/-8/{\scriptsize(0,3)}, D/4.0/-6/D, L4/4.0/-7/{\scriptsize(0,4)}, L3/4/-8/{\scriptsize(0,5)}, L12/5.0/-3/{\scriptsize(0,1)}, L9/5/-4/{\scriptsize(0,2)}, H/6.75/-2/H, I/6.0/-3/I, L14/6.0/-4/{\scriptsize(1,2)}, L13/6/-5/{\scriptsize(1,4)}, J/7.5/-3/J, L16/7.0/-4/{\scriptsize(2,4)}, L15/7/-5/{\scriptsize(2,5)}, L17/8/-4/{\scriptsize(1,5)} }
        \node[inner sep=1pt] (\l) at (\x,\y) {\t};
        \foreach \u/\v in {A/E,A/F,E/L7,E/L8,F/G,F/H,G/L11,G/L12,B/C,B/D,C/L1,C/L2,D/L4,H/I,H/J,I/L14,J/L16,J/L17} \draw (\u)--(\v);
        \foreach \u/\v in {L7/L6,L6/L5,L11/L10,L10/B,L2/L0,L4/L3,L12/L9,L14/L13,L16/L15} \draw[dashed] (\u)--(\v);
      \begin{scope}[yshift=-1.2cm,xshift=-0.2cm]
        \foreach \u/\idx/\interrupts [count=\i from 1] in { 
            A/1/{(2,8,0,2) (0,10,1,2)}, 
            B/0/{(1,0,1,0)}, 
            C/1/{(2,1,0,1) (0,2,0,0)}, 
            D/1/{(0,1,1,0)}, 
            E/2/{(1,2,0,1) (0,1,0,2) (3,1,1,1)}, 
            F/0/{(1,3,1,1)}, 
            G/2/{(1,2,1,2) (3,2,0,0) (0,3,1,0)}, 
            H/0/{(1,1,1,2)}, 
            I/1/{(0,1,1,1)}, 
            J/1/{(0,1,1,2) (2,1,1,1)} } {
            \node at (11, -\i*0.6) {\small\u};
            \node at (11.5, -\i*0.6) {\small\idx};
            \node[right] at (11.7, -\i*0.6) {\small\interrupts};
        }
        \node[rotate=45,right] at (10.75,-0.3) {\footnotesize Internal node};
        \node[rotate=45,right] at (11.5,-0.3) {\footnotesize Anchor child};
        \node[rotate=45,right] at (12.7,-0.3) {\footnotesize Interrupts};
        \node[right] at (16,0.5) {\footnotesize (child index, local rank, left/right, row)};
        \node[right] at (10.65,-6.9) {\small DFS events: 1\,1\,0\,0\,0\,0\,1\,3\,0\,1\,0\,0\,1\,0\,0\,0\,0\,1\,0\,0\,1\,0\,0\,1\,0\,0\,0};
        \draw[-latex] (16,0.5) to[out=-180,in=-270] (15,-0.2);
      \end{scope}
    \end{scope}
  \end{tikzpicture}
  \\[6ex]
  \newcommand{\UB}[3][l1D1r]{\raisebox{-.5ex}{\makebox[0pt][l]{$\aunderbrace[#1]{\hspace{#2}}_{\text{\begin{minipage}[c]{#2}\centering\small #3\end{minipage}}}$}}}
  \newcommand{\OB}[3][L1U1R]{\raisebox{2ex}{\makebox[0pt][l]{\small$\aoverbrace[#1]{\hspace{#2}}^{\text{\small #3}}$}}}
  \newcommand{\OOB}[3][L1U1R]{\raisebox{5.5ex}{\makebox[0pt][l]{\small$\aoverbrace[#1]{\hspace{#2}}^{\text{\small #3}}$}}}
  \newcommand{\OOOB}[3][L1U1R]{\raisebox{9ex}{\makebox[0pt][l]{\small$\aoverbrace[#1]{\hspace{#2}}^{\text{\small #3}}$}}}
  {\small
  $
  \UB{2em}{$m$}0111%
  \UB{3em}{$n$}001011%
  \UB{28em}{Parenthesis representation of $T$}%
  \underline{1}%
  \OOB{7.75em}{B}\underline{1}%
  \OB{4em}{C}11010100%
  \OB{3em}{D}110100%
  0%
  \OB{5em}{E}1101010100%
  \OOOB{14em}{F}1%
  \OB{5em}{G}1101010100%
  \OOB{8em}{H}1%
  \OB{3em}{I}110100%
  \OB{4em}{J}110101%
  \underline{00000}
  $
  \\[2ex] 
  $
  \raisebox{2.5ex}{\rlap{\rotatebox{90}{anchor}}}%
  \UB{11em}{\clap{A anchor \& interrupts}}\underline{10}%
  \OB{5em}{(2,8,0,2)}0100010001%
  \OB{5em}{(0,10,1,2)}0001010101% 
  \UB{4em}{B}\underline{0}%
  \OB{3.5em}{(1,0,1,0)}1000100%
  \UB{8em}{C}\underline{10}%
  \OB{3.5em}{(2,1,0,1)}0110010%
  \OB{3.5em}{(0,2,0,0)}0001000%
  \UB{3em}{D}\underline{1}%
  \OB{2.5em}{(0,1,1,0)}01100%
  \UB{11.5em}{E}\underline{01}%
  \OB{3.5em}{(1,2,0,1)}1001010%
  \OB{3.5em}{(0,1,0,2)}0010001%
  \OB{3.5em}{(3,1,1,1)}1110110%
  \UB{4.5em}{F}\underline{0}%
  \OB{4em}{(1,3,1,1)}11100110%
  $
  \\[1ex]
  $
  \UB{11.5em}{G}\underline{01}%
  \OB{3.5em}{(1,2,1,2)}1001101%
  \OB{3.5em}{(3,2,0,0)}1101000%
  \OB{3.5em}{(0,3,1,0)}0011100%
  \UB{4em}{H}\underline{0}%
  \OB{3.5em}{(1,1,1,2)}1100101%
  \UB{3em}{I}\underline{1}%
  \OB{2.5em}{(0,1,1,1)}01110%
  \UB{8em}{J}\underline{10}%
  \OB{3.5em}{(0,1,1,2)}0010101%
  \OB{3.5em}{(2,1,1,1)}0110110%
  \UB{19em}{DFS events (unary $i \equiv 0^i 1$)}0101111101\OB{1.75em}{value 3}000110111011111011101110111\underline{1}
  $
  }
  \\[2ex]
  \caption{The encoding of a $3 \times 6$ matrix $M$ using the encoding from \cref{sec:optimal}.
    To get a more interesting decomposition tree $T$, a larger $\alpha$ is used than in the real algorithm (in the figure $\alpha=\bigl\lfloor\sqrt{|C|}\bigr\rfloor$).}
  \label{fig:optimal-encoding}
\end{figure}

\paragraph{Encoding.}

The encoding starts with the values $m$ and $n$, 
and a parenthesis representation of the hierarchical decomposition tree~$T$.
This initial part of the encoding allows us to compute for each node of $T$ 
its number of children and the number of leaves in the subtree.
The remaining part of the encoding is devoted to assign cells to the leaves of~$T$.
To avoid using $\ceil{\lg N}$ bits per leaf to identify the corresponding cell in $M$, 
we identify cells in~$M$ relative to existing known cells using the notion of $L$-adjacency,
in a DFS traversal of $T$ with \emph{interrupts}.

We denote the first cell we identify in a component~$C$ to be the \emph{anchor cell} of the component.
The anchor for the root of $T$ is the top-left cell $(0,0)$.
On the path from a node to the leaf corresponding to its anchor cell 
we store for each node the index of the child containing the anchor,
denoted the \emph{anchor child}
(shown as bold arrows in $T$ in \cref{fig:optimal-encoding}).

To identify the cells at the leaves of~$T$ we do a DFS traversal of $T$ with interrupts. 
Given the anchor cell for a component, we recursively traverse the path in $T$ to the leaf (using the anchor child indexes).
We first return from a node~$C$ when all leaves in the subtree have been identified with their cells.
An interrupt at a leaf $c$ starts a recursive DFS traversal at a node $C$ in $T$ to the left of the path to the leaf~$c$, 
where no leaf of~$C$ has been assigned a cell.
The cells of~$M$ assigned to cells so far are stored in a global set~$L$.
Whenever we assign a cell~$c$ to a leaf, 
we check if it is $L$-adjacent to any cell~$c'$ that would be to the left of $c$ in $T$, 
and that has not been assigned a cell yet. 
For each such cell~$c'$, we identify the largest component $C_i$ not containing $c$ and where the parent component~$C$ contains both~$c$ and~$c'$.
We interrupt the visit at~$c$, and recursively identify the cells of~$C_i$ using $c'$ as its anchor, before continuing with~$c$.
Interrupts are illustrated with dashed edges in the DFS traversal DFS$(T)$ in \cref{fig:optimal-encoding}, where, e.g., 
the visit to $(2,2)$ is interrupted to recursively visit B with anchor cell~$(2,3)$.
When done with a leaf or internal node we return to the parent. 
If this node~$C$ still has children with unassigned cells,
we pick such a child~$C_i$ that has an cell~$c'$ that is $L$-adjacent 
to a cell~$c$ already assigned to a leaf below~$C$. 
This is possible, since we know by construction that $C$ was $L$-connected (\cref{lem:sizeCi-optimal}).
We recursive visit $C_i$ with anchor $c'$.
We store such a child visit in the list of interrupts at node~$C$,
such that the list of interrupts at a node~$C$ is simply 
the order we should visit the none-anchor children of~$C$ 
together with their anchor cells.
Solid edges in DFS$(T)$ in \cref{fig:optimal-encoding} show these recursive calls
(except the leftmost solid child edge of each node that corresponds to following anchor children); 
examples are $c'=(1,1)$ that is $L$-adjacent to $c=(1,0)$, 
and $c'=(2,1)$ that is $L$-adjacent to $(1,1)$.

The details of our encoding are the following consecutive four parts (see \cref{fig:optimal-encoding}, bottom):

\begin{itemize}
  \item 
    Encoding of $m$ and $n$ using $2\ceil{\lg m}$ and $2\ceil{\lg n}$ bits, respectively.
  \item 
    Encoding of $T$ in parenthesis representation requiring at most $2(2N-1)$ bits, 
    since each $T$ has exactly $N$ leaves and at most $N-1$ internal nodes, 
    each with at least two children.
  \item For each internal node~$C$, 
    in a left-to-right pre-order traversal of $T$, 
    we store the index of the anchor child followed by 
    the interrupts of the node in the order the children should be visited during the DFS traversal. 
    For a node with $k$ children the index of the anchor child requires $\ceil{\lg k}$ bits.
    Each of the $k-1$ interrupts at node~$C$ stores the anchor cell $c_i$ of a child~$C_i$, 
    where the anchor cell $c_i$ is identified relative to a cell~$c$ already assigned to a leaf in $C$. 
    We identify $c$ by storing its \emph{local rank} in the subtree~$C$, i.e., 
    the left-to-right index~$j$ of the leaf corresponding to $c$ in the subtree rooted at $C$.
    The local rank requires $\ceil{|C|}$ bits.
    It is a requirement that $c_i$ and~$c$ are $L$-adjacent, where $L$ are the cells to the left of $C$ in~$T$.
    When $c_i$ and $c$ are $L$-adjacent it is sufficient to store 
    a bit indicating if $c_i$ is to the left or right of $c$, 
    and in which row~$r$ the anchor $c_i$ is stored.
    The interrupt is represented by the four values
    $(i, j, \mathit{left}/\mathit{right}, r)$ using $\ceil{\lg k}$, $\ceil{\lg |C|}$,~1, and $\ceil{\lg m}$ bits, respectively.
  \item 
    We store the order to process the interrupts as a sequence of \emph{DFS events}, 
    that is a sequence of integers in the order of the interrupted DFS traversal: 
    A zero when we are done with a leaf, 
    and a positive integer for an interrupt. 
    For an interrupt at a cell~$c$ with ancestor~$C$,
    where the interrupt is to visit a child~$C_i$,
    we store the number of edges from $c$ to $C$.
    The values are stored in unary.
    In \cref{fig:optimal-encoding} the DFS event ``3'' 
    corresponds to the interrupt when visiting cell $c=(2,2)$ 
    to recursively visit~B with anchor cell~$c'=(2,3)$, 
    where there are 3 edges from the leaf assigned cell~$(2,2)$ to A in $T$,
    and A is the parent of B in $T$
\end{itemize}

\paragraph{Space analysis.}

The encoding of $m$, $n$ and the parenthesis structure of $T$ requires a total of at most 
$2\ceil{\lg m}+2\ceil{\lg n}+2(2N-1) = O(N)$ bits.
We next consider the space usage for the anchors, interrupts and DFS events. 

By the choice of $\alpha = \max \left\{1, \floor{\frac{\sqrt{|C|/2}-1}{m+1}+1}\right\}$, 
\cref{cor:subcomponent-size} implies
that any child component $C_i$ of a component $C$ satisfies $|C_i|\leq |C|/2$, i.e.,
the depth of the subtree for any component $|C|$ is at most $\floor{\lg |C|}$.
We next argue that for a sufficiently large component~$C$, where $|C| \geq (8m)^4$, 
the number of children of~$C$ in $T$ is bounded.
\Cref{lem:sizeCi-optimal} implies that the size of each component $C_i$ is at least 
\[
\alpha 
= \Biggl\lfloor{\frac{\sqrt{|C|/2}-1}{m+1}+1}\Biggr\rfloor
\geq \frac{\sqrt{|C|/2}-1}{m+1}
\geq \frac{\frac{1}{2}\sqrt{|C|/2}}{2m}
\geq \frac{\sqrt{|C|}}{8m}
\geq \frac{\sqrt{|C|}}{|C|^{1/4}}
\geq |C|^{1/4}\;,
\]
since $m \geq 1$ and $|C| \geq 8$ when $|C| \geq (8m)^4$. 
If follows that $C$ is decomposed into at most $|C|/|C|^{1/4}=|C|^{3/4}$ components.

For a node $C$ with $k$ children the space usage for the anchor is $\ceil{\lg k}$ bits. 
Each of the $k-1$ interrupts requires $\ceil{\lg k}+\ceil{\lg |C|}+1+\ceil{\lg m}$ bits. 
A DFS event for this node must be triggered by a leaf in the subtree rooted at $C$, and this path contains at most $\lg |C|$ internal nodes. 
Since DFS events are written in unary the event requires at most $1+\lg |C|$ bits, i.e.,
for the at most $k-1$ DFS events for this node the total number of bits is at most $(k-1)(1+\lg |C|)$.
It follows that the total space usage for an internal node~$C$ with $k$ children is $O(k(\lg |C|+\lg m))$ bits.

Since there are at most $2N-2$ children in the tree, 
and nodes with $|C|< (8m)^4$ require at most $O(\lg m)$ bits per child, 
such nodes require in total $O(N\lg m)$ bits. 
For the remaining nodes, with $|C|\geq (8m)^4$, 
we can assign each such a node the level~$i=\ceil{\lg |C|}$, 
i.e., $2^{i-1} < |C| \leq 2^i$. 
Since the child components have at most half the size of the parent component, 
all components with the same level $i$ must be disjoint, i.e., 
there are at most $N/2^{i-1}$ components with level~$i$ and each has at most $(2^i)^{3/4}$ children. 
The number of bits for a level~$i$ node is $O\bigl((2^i)^{3/4} \cdot (\lg 2^i + \lg m)\bigr)$, and
the total number of bits becomes
\[
O\Biggl(N \lg m + \sum_{i=1}^{\infty} \frac{N}{2^i} \cdot (2^i)^{3/4} \cdot (i + \lg m)\Biggr)
=  O(N \lg m)\;.
\]

\begin{theorem}
  \label{thm:optimal-space}
  There exists a 2D-RMQ encoding using $O(N\lg m)$ bits.
\end{theorem}

\paragraph{Redundant bits.}

In the $O(N\lg m)$ encoding described above there are some redundant bits 
that can be omitted from the representation. 
Omitting these bits do not change the asymptotic space complexity.
The redundant bits are underlined in \cref{fig:optimal-encoding}, bottom.
The bits which can be omitted are the following:

\begin{itemize}
\item 
  In the parenthesis representation of $T$, 
  the first two bits are always 1 for $N \geq 2$, 
  since $T$ has at least two levels, i.e., 
  the root always has a leftmost child. 
  Furthermore, the trailing 0s can be omitted, 
  since after having identified $N-1$ leaves, 
  we know that the next 1 must be the last leaf, 
  and all trailing bits of the binary representation of $T$ are 0 
  (the number of 0s that can be omitted depends on the depth of the rightmost leaf in $T$).
\item 
  For each internal node we can omit the bits identifying the anchor child, 
  since each internal node has exactly one interrupt for each of the remaining children, 
  i.e., the anchor child of a node is the unique child with no interrupt.
\item
  In the DFS events, the last bit is always 1 and can be omitted, 
  since it just states to return from the last leaf when all leaves have been an assigned a cell.
\end{itemize}

\paragraph{Queries.}

To answer a query, the overall idea is to reconstruct $T$ together
with the mapping of leaves to cells. 
We can then construct an $m \times n$ matrix $M'$ by
assigning values $N,N-1,\ldots,1$ to the cells 
according to a left-to-right traversal of the leaves of $T$
(see \cref{fig:optimal-encoding}).
A 2D-RMQ query can now be trivially answered by scanning the query range in $M'$ to identify the cell with smallest value.

By decoding $m$, $n$ and the parenthesis representation of~$T$, 
we have the dimensions of the stored matrix and the structure of $T$,
together with the sizes of each subtree and the degrees of each node, 
values required to be able to know the number of bits to decode for local ranks and child indices.
Given this we can for each node decode the anchor child and the list of interrupts 
to be processed during the subsequent DFS traversal.
Finally we perform the DFS traversal on $T$ and assign cells to the leaves, starting with anchor cell $(0,0)$ at the root.
At each leaf we can from the sequence of DFS events decode if the next step is to perform an interrupt or return.
Interrupts move to the ancestor indicated by the DFS event and pops the next child and anchor child from the nodes list.
For an internal node we first return when all children have been processed from the list of interrupts.
Crucial for the decoding is that during the decoding we keep track of all the cells decoded so far in a set~$L$, 
such that we can identify the anchor cells as $L$-adjacent cells to existing assigned cells.

% --------------------------------------------------------------------
\section{Conclusion}
\label{sec:conclusion}
% --------------------------------------------------------------------

We have settled the encoding complexity of the two dimensional range
minimum problem as being $\Theta(N\lg m)$. 
The constant in our encoding seems quite high, and an open problem is to reduce the constant factor in the encoding size. 
In the worst case, a query
algorithm requires to decode the complete encoding to be able to answer
queries in time $O(N)$ and $O(N\lg N)$ bits of additional space. 
It remains an open problem to construct a data structure with
the same asymptotic space bound supporting efficient queries, ideally in $O(1)$ time.
One bottleneck in our preprocessing is the sorting of all entries of the matrix, 
that requires $\Omega(N\lg N)$ time if the entries of the matrix only can be compared 
(we do not discuss the construction time of data structure, but achieving $O(N\lg N)$ seems nontrivial). 
Another open problem is if there exist an optimal $O(N\lg m)$ bit encoding that can be constructed in $O(N\lg m)$ time.

Proof-of-concept implementations in Python~3.15 of the encodings described in \cref{sec:components,sec:optimal} can be found at \url{https://github.com/gsbrodal/2d-rmq}.

% --------------------------------------------------------------------
\bibliographystyle{plainurl}
\bibliography{rmq}
% --------------------------------------------------------------------

\newpage

\begin{appendix}

% --------------------------------------------------------------------
\section{Notation}
% --------------------------------------------------------------------

\begin{tabular}{ll}
  Notation & Description \\
  \hline
  $A$ & 1D array, $A[1..n]$ \\
  $M$ & 2D input matrix, $M[1..m,1..n]$ \\
  $m\leq n$ & $M$ is an $m\times n$ matrix \\
  $N$ & size of $M$, $N=mn$  \\
  $i,i_1,i_2,r$ & row index; $i$ index in $C_i$\\
  $j,j_1,j_2$ & column index \\
  $c,c_1,c_2,\ldots$ & cells of $M$, $c=(i,j)$; $c$ constant in indexing results \\
  $q$ & query rectangle \\
  $\Rect{c_1,c_2}$ & rectangle spanned by cells $c_1$ and $c_2$ \\
  $\RectOpen{c_1,c_2}$ & $\Rect{c_1,c_2} \setminus \{c_1, c_2\}$ \\
  $T$ & tree with leaves being the cells of $M$ \\
  $\alpha$ & component size parameter \\
  $C,C_1,C_2,\ldots,C_k$ & components of cells, $C_1,\ldots,C_k$ a partion of $C$ \\
  $\hat{C}$ & parent component of a child component $C_i$ \\
  $k$ & number of components in a partition \\
  $S$ & set of cells \\
  $G_S, \G{S}{L}$ & adjacency graphs \\
  $E$ & edges of $G_S$ \\
  $R,L$ & leaves to the left/right of a component $C$ in $T$ \\
  $R_i,L_i$ & leaves to the left/right of a component $C_i$ in $T$ \\
  $S_i$ & cells in $S$ when $C_i$ has been constructed, $C_i \subseteq S_i \subseteq C_i \Cup R_i$ \\
  $\ell$ & recursion level, level index in $T$, $0 \leq \ell \leq K$ \\
  $K$ & depth of recursive partition \\
  $N_{\ell}$ & component size $\leq N_\ell$ at level $\ell$, $N_{\ell+1}=2m\ceil{\lg N_{\ell}}$ \\
  $I_i$ & interval union-find structure for row $i$ of $M$ \\
  $R_{i_1 i_2}$ & multi-row structure \\
  \hline
\end{tabular}

\end{appendix}

% --------------------------------------------------------------------
\end{document}